\documentclass[11pt,letterpaper]{article}
\usepackage{legox-template}
\usepackage{amsmath,amssymb,booktabs,array,tabularx,multirow,colortbl}
\usepackage{enumitem,placeins,listings}
\usepackage[font=small,labelfont=bf]{caption}
\title{LegoReview: Scaling Code Review Data with Verification from Pull Request Histories}
\renewcommand{\LegoXAuthors}{%
\LegoXAuthor{Ruoyu Wang}{1}\LegoXAuthorSep
\LegoXAuthor{Jierun Chen}{2,\dagger}\LegoXAuthorSep
\LegoXAuthor{Yuxin Jiang}{2}\LegoXAuthorSep
\LegoXAuthor{Chaofan Tao}{2}\LegoXAuthorSep
\LegoXAuthor{Shaowei Wang}{2}\LegoXAuthorSep 
\LegoXAuthor{Sidi Yang}{3}\\
\LegoXAuthor{Conghao Xiong}{2}\LegoXAuthorSep
\LegoXAuthor{Yiming Du}{2}\LegoXAuthorSep
\LegoXAuthor{Tiezheng Yu}{2}\LegoXAuthorSep
\LegoXAuthor{Kim-Hui Yap}{1}\LegoXAuthorSep
\LegoXAuthor{Lifeng Shang}{2}\LegoXAuthorSep
\LegoXAuthor{Xiao-Hui Li}{2}\LegoXAuthorSep
\LegoXAuthor{Haoli Bai}{2,\dagger}}
\renewcommand{\LegoXAffiliations}{%
$^{1}$NTU\LegoXAuthorSep $^{2}$Huawei Technologies\LegoXAuthorSep $^{3}$HKU \LegoXAuthorSep
$^{\dagger}$Corresponding authors}
\renewcommand{\LegoXLinks}{%
\footnotesize
\LegoXLinkIcon{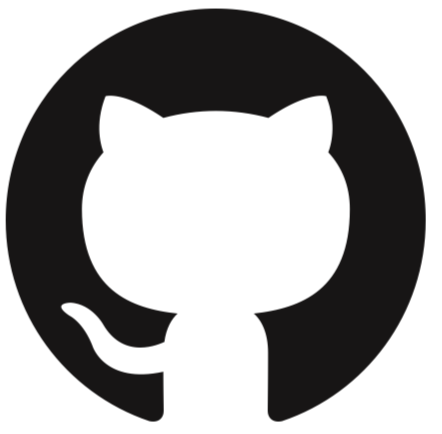}\hspace{0.35em}%
\href{https://github.com/LegoX/Lego-Review}{\texttt{LegoX/LegoReview}}\hspace{1.6em}%
\LegoXLinkIcon{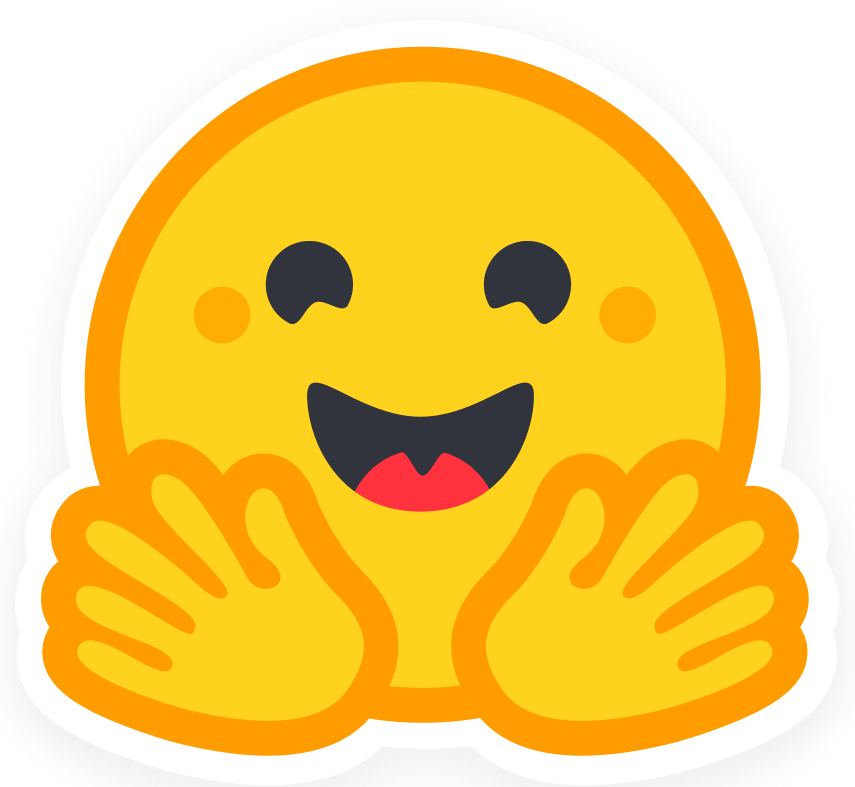}\hspace{0.35em}%
\href{https://huggingface.co/collections/Lego-X/lego-review-6ae3817be62c45404407dfdb}{\texttt{Lego-X/LegoReview}}}
\hypersetup{pdftitle={LegoReview: Scaling Code Review Data with Verification from Pull Request Histories},pdfauthor={Ruoyu Wang, Jierun Chen, Yuxin Jiang, Chaofan Tao, Shaowei Wang, Sidi Yang, Conghao Xiong, Yiming Du, Tiezheng Yu, Kim-Hui Yap, Lifeng Shang, Xiao-Hui Li, Haoli Bai},pdfsubject={Scalable code review with verification from PR histories}}

\lstdefinestyle{paperprompt}{
  basicstyle=\small\ttfamily,
  columns=fullflexible,
  keepspaces=true,
  breaklines=true,
  breakatwhitespace=true,
  showstringspaces=false,
  frame=single,
  framerule=0.3pt,
  xleftmargin=0.5em,
  xrightmargin=0.5em,
  framexleftmargin=0.4em,
  framexrightmargin=0.4em,
  aboveskip=0.6\baselineskip,
  belowskip=0.6\baselineskip
}

\newcommand{\legobench}{\mbox{LegoReview-Bench}}
\newcommand{\legomodel}{\mbox{LegoReview-35B-A3B}}
\newcommand{\legotask}{\mbox{LegoReview-Task}}
\newcommand{\legotraj}{\mbox{LegoReview-Traj}}

\begin{document}
\maketitle
\begin{abstract} 
As coding agents write a growing share of software, automated code review becomes increasingly necessary. Training capable reviewers calls for scaling verifiable tasks and verified trajectories. However, code review produces open-ended, natural-language findings whose correctness cannot be verified simply by running tests. We observe that pull request (PR) histories provide an implicit verification signal: discussions, code revisions, and other actions reveal which findings were accepted or fixed and which were withdrawn or rejected. Therefore, we introduce LegoReview, a pipeline that reconstructs reviewed code snapshots from merged GitHub PRs and uses their discussions and revisions to construct verifiable review tasks and verify training trajectories. From 556k merged PRs, we build 168k review tasks and 60k verified trajectories, spanning eight programming languages and eight finding categories such as correctness, maintainability, and design. Fine-tuning Qwen3.5-35B-A3B-Base on just 1k verified trajectories raises F1 score from 5.7 to 43.1 on our proposed \legobench{}, and scaling to 60k raises it further to 56.1. Further, the benefits of review training extend to coding tasks like feature implementation and issue resolution: compared to coding-only training, joint training with review trajectories raises scores from 26.5 to 31.9 on DeepSWE and from 62.8 to 70.6 on SWE-bench Pro V2 Hard. Behavioral analysis suggests that review training encourages more frequent code checks during implementation and improves the recognition and revision of incorrect patches.
\end{abstract}
\vspace{-10pt}

\begin{figure}[H]
\centering
\includegraphics[width=\linewidth]{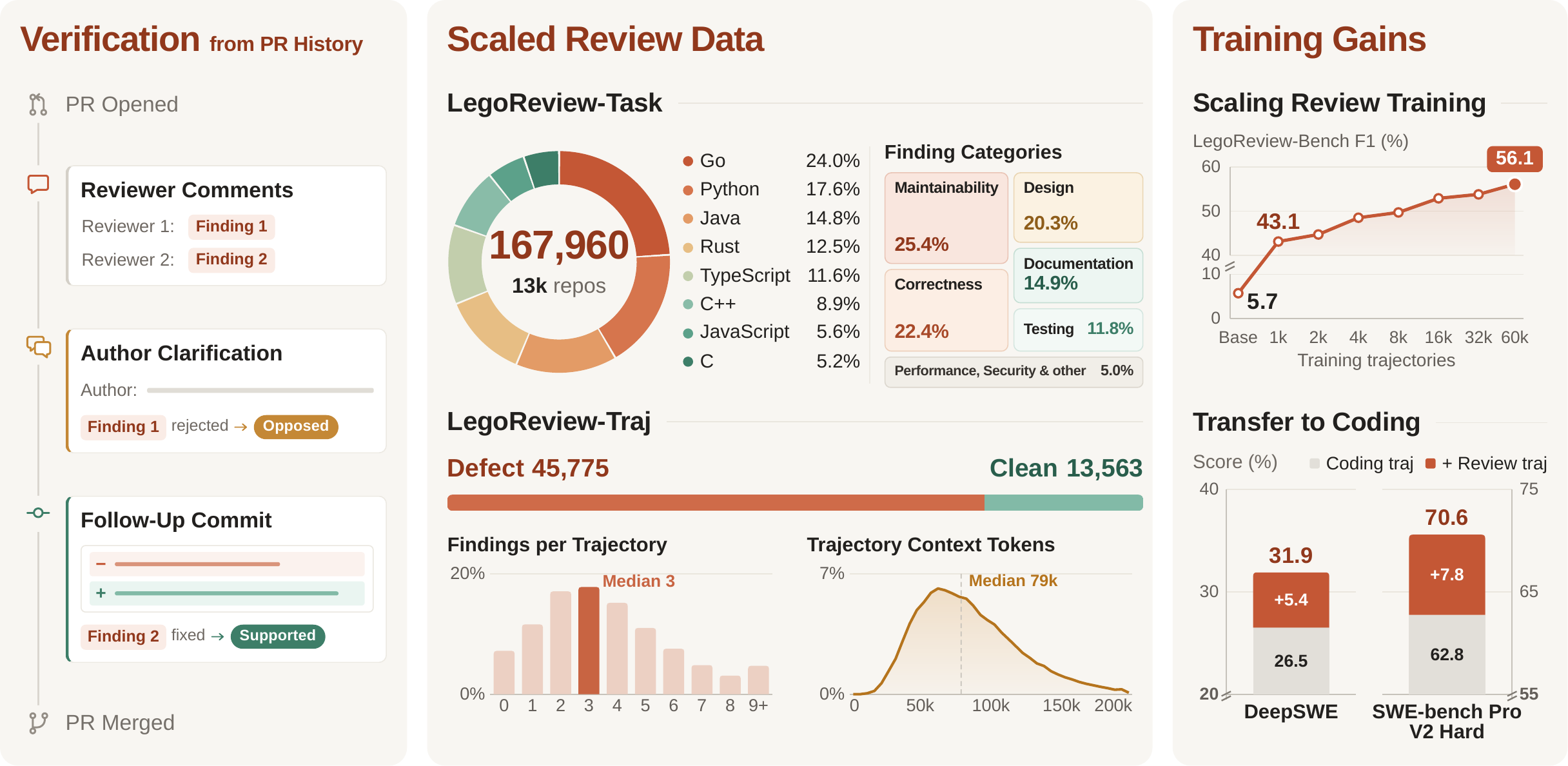}
\caption{By tracing discussions and follow-up commits to verify review findings (left), LegoReview produces 168k review tasks and 60k verified trajectories across eight languages and eight finding categories (middle), enabling steady scaling in review performance and clear gains on coding tasks (right).}
\label{fig:teaser}
\end{figure}

\section{Introduction}
\label{sec:intro}

Coding agents are increasingly capable of implementing features, resolving issues, and even constructing software repositories from scratch~\citep{codex,openhands,swerebench,swedev, denovoswe}.
As they take on more development work, the bottleneck shifts from writing changes to reviewing them~\citep{ccrab,rovodev}.
A reviewer must inspect a change in its repository context, find actionable problems, and decide when no blocking problem remains~\citep{codereviewer,swrbench,aacrbench}. Training reviewers to acquire these abilities calls for verifiable review tasks and verified trajectories at scale.

For many implementation and issue-resolution tasks, executable tests check the resulting patch and determine which trajectories enter training~\citep{swesmith,swerebenchv2,swelego}.
Review findings, however, are open-ended descriptions that cannot generally be checked by running tests. 
A report may correctly request changes after identifying one defect while overlooking others or raising unsupported concerns~\citep{swereview}. Selecting reliable training trajectories therefore requires a verification signal at the level of individual findings.

We observe that pull request (PR) histories provide such a signal. Review discussions identify candidate findings; replies, subsequent commits, and review decisions reveal how those problems were handled (Figure~\ref{fig:teaser}). We label findings with evidence of acceptance or a fix as \textit{supported}, and those withdrawn or explicitly rejected as \textit{opposed}; missing or conflicting evidence yields \textit{uncertain}. These outcomes make PR history a useful finding-level verification signal.

We build LegoReview around this signal in two stages (Figure~\ref{fig:data-construction}). First, we construct defect tasks from the first reviewed PR snapshots, with reference findings consolidated from review discussions and checked against those snapshots. We also validate approved final snapshots as clean tasks with no unresolved review findings. Second, a teacher agent generates review trajectories without access to PR histories or reference findings. We retain defect-task trajectories verified against the references and clean-task trajectories whose reports accept the change without high-priority findings. This process turns 556k merged PRs into 168k review tasks and retains 60k of 154k released teacher trajectories for training. In an audit of 100 PRs, 94.9\% of supported high-priority reference findings describe technically valid problems.

To evaluate both defect detection and clean-change recognition, we also introduce \legobench{}, comprising 64 defect and 11 clean tasks from current benchmarks including SWE-bench Pro~\citep{swebenchpro} and DeepSWE~\citep{deepswe}. To ensure high quality, we construct its reference findings from historical review comments and independent code reviews, then validate each against the code. 

We use the constructed trajectories as training data to study how review performance scales with data volume, how finding-level verification and clean examples affect training, and whether review training also benefits coding. Our experiments show that:
\begin{itemize}[leftmargin=*]
\item \textbf{Review performance scales with verified data.}
Fine-tuning Qwen3.5-35B-A3B-Base on just 1k verified trajectories raises \legobench{} F1 from 5.7 to 43.1, and scaling to 60k raises it further to 56.1 
(Figure~\ref{fig:scaling}). The gains extend to the Martian benchmark, where F1 rises from 3.2 to 43.1 (Table~\ref{tab:review-performance}).
\item \textbf{Finding-level verification and clean examples improve review training.}
At 8k trajectories, finding-level verification outperforms decision-level verification (49.7 v.s. 46.5 F1; Table~\ref{tab:data-selection}). At 1k, including 20\% clean trajectories raises \textit{Clean Rate} from 75.8\% to 90.9\% (Table~\ref{tab:clean-mixture}).
\item \textbf{Review training also benefits coding.}
Compared with coding-only training, joint training with review trajectories raises Qwen3.6-27B's initial task-resolution rates from 26.5\% to 31.9\% on DeepSWE and from 62.8\% to 70.6\% on SWE-bench Pro V2 Hard (Table~\ref{tab:joint-training}). Behavioral analysis suggests that joint training encourages native code checks more frequently and improves the recognition and revision of incorrect patches (Figure~\ref{fig:joint-training-behavior}).
\end{itemize}


%

\section{Data Construction}
\label{sec:construction}
\label{sec:verifier}

\begin{figure}[!t]
\centering
\includegraphics[width=\linewidth]{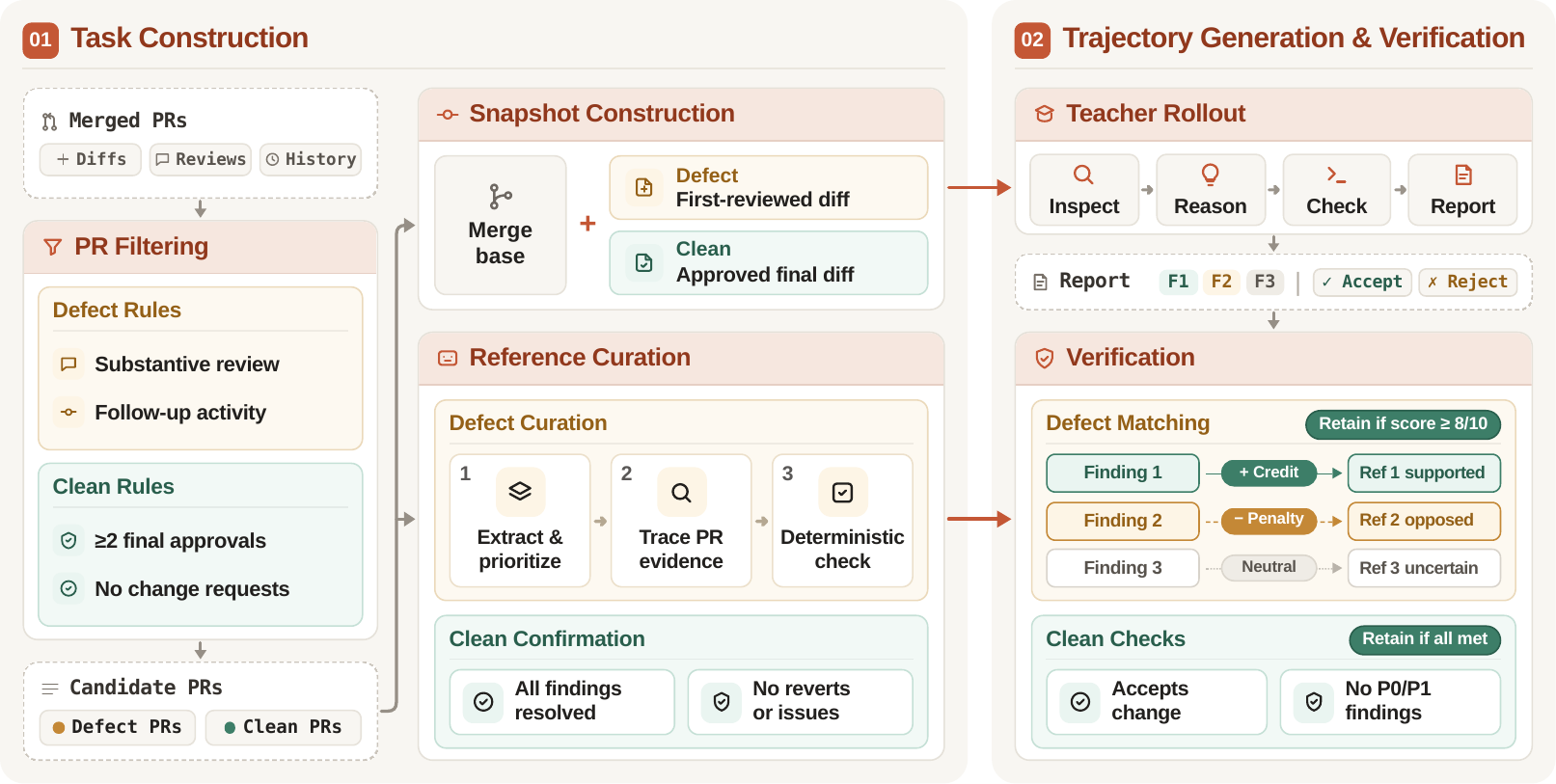}
\caption{LegoReview data construction pipeline. Task construction filters PRs,
reconstructs review snapshots, and curates reference findings through
prioritization, evidence tracing, and deterministic checks. Clean
candidates are checked for unresolved findings, post-merge reverts,
and linked defect issues. Trajectory generation and verification
retains teacher trajectories scoring at least 8/10 against references
for defect tasks, and those whose reports accept the change without
P0/P1 findings for clean tasks.}
\label{fig:data-construction}
\label{fig:episode}
\end{figure}

Our pipeline converts merged PRs into review tasks and verified review
trajectories in two stages (Figure~\ref{fig:data-construction}).
First, we construct two types of tasks. Defect tasks use the first
reviewed version of a PR, with reference findings collected and labeled
from its review history. Clean tasks use the approved final version,
after checking that all review findings are resolved and no post-merge
reverts or linked defect issues are found.
Second, a teacher agent rolls out a review trajectory for each task,
ending with a final report. For defect tasks, we retain trajectories
that pass verification against the reference findings. For clean tasks,
we retain those whose reports accept the change without high-priority findings.

\subsection{Task Construction}
\label{sec:pr-selection}

We construct two kinds of review tasks. A \textit{defect task} contains a change with at least one finding supported by its PR history. A \textit{clean task} presents an approved change whose history contains no unresolved findings. For defect tasks, we use the first reviewed snapshot, which shows the change as reviewers first encountered it. For clean tasks, we use the approved final PR head.

\paragraph{PR filtering.}
A defect candidate needs at least one substantive comment from a
non-author reviewer, that is, an inline comment or a non-approving review
body beyond a bare approval such as ``LGTM'', together with further review
activity or code revisions that show how the comment was handled. A clean candidate needs approval of the final
PR head by at least two distinct human reviewers other than the author, with no unresolved change request left on that head.

\paragraph{Snapshot construction.}
For defect tasks, we use the first reviewed snapshot, which shows the
change as reviewers first encountered it. For clean tasks, we use the
approved final PR head.
We restore each review snapshot by fetching the repository's merge-base
commit and applying the PR diff at that snapshot as uncommitted changes.
The general-purpose execution environment provides a shell and basic
command-line tools, leaving repository-specific dependency and test setup
to the agent as needed.

\paragraph{Reference curation.}
A curation agent processes each PR history in one session to produce
reference findings for defect tasks and validate clean candidates.

We construct one reference finding for each distinct problem raised during
review. The curation agent, built on GLM-5.3-Flash, reads the PR episode, including review discussions and decisions, revision and merge events, and the associated participants. It receives full PR diffs at reviewed snapshots. The agent separates multiple problems within a comment and merges
repeated descriptions across threads. It then inspects the
relevant code to assign a priority from P0 to P3. High-priority (P0/P1) findings describe problems that should be fixed before merge, while low-priority (P2/P3) findings concern improvements and nits.

The agent next traces how each finding was handled in the PR history.
It reads subsequent replies and checks later diffs, including available commit diffs, for edits that address the reported problem.
The agent cites the relevant review decision, quotation, or code edit as
evidence. After the session, a deterministic checker checks these
citations against the PR records.
We map explicit acceptance by the author or a maintainer,
a change request in the source review, or a demonstrated fix to
\textit{supported}. We assign \textit{opposed} when the reviewer withdraws
the finding, or when the author or a maintainer explicitly rejects it. 
Missing or conflicting evidence yields \textit{uncertain}.
These labels describe how findings were handled in the PR history. We separately assess whether the reported problems hold in the code in Section~\ref{sec:reference-audit}.
Appendix~\ref{sec:instance-curation-details} gives the detailed evidence rules.

We combine findings across reviewed PR snapshots into one
reference set for each defect task. Findings raised on the first reviewed
snapshot enter this set directly. For findings raised later, the agent
checks the first reviewed snapshot's diff and retains only those already
present there. The agent also marks problems that predate the PR as pre-existing. We
retain the task when this set contains at least one \textit{supported}
finding.

For clean candidates, the curation agent confirms that every finding raised
during review was fixed, withdrawn, or explicitly rejected. 
We also check collected post-merge Issues and reverts. We exclude a candidate if an Issue links a concrete defect to the PR or if a revert of the PR's changes has landed.

\subsection{Trajectory Generation and Verification}
\label{sec:rollouts}
\label{sec:construct}
\label{sec:selection}

\paragraph{Teacher rollout.}
A teacher, GLM-5.3-Flash in the OpenHands scaffold~\citep{openhands},
reviews the reconstructed repository snapshot with the PR title and
description. Historical discussions and reference findings are not
included in its input. The teacher
inspects files, searches the repository, and runs shell commands to
identify actionable problems introduced by the change, and submits a
structured report containing its findings and a review decision. The resulting review trajectory includes the agent's reasoning, tool interactions, and final report.

\paragraph{Trajectory verification.}
For defect tasks, a GLM-5.3-Flash verifier matches the generated findings against the reference findings at the review snapshot, allowing differences in wording or proposed repairs. The score credits correct review decisions and recovery of supported high-priority findings, while penalizing the inclusion of \textit{opposed} findings. Unmatched findings are neither credited nor penalized because PR histories do not establish their validity. We retain trajectories with a score of at least 8. For clean tasks, we retain trajectories whose reports accept the change without high-priority findings, while allowing low-priority feedback.

%


\section{Data Analysis}
\label{sec:dataset}
\label{sec:dataset-overview}

\begin{figure}[!t]
\centering
\includegraphics[width=\linewidth]{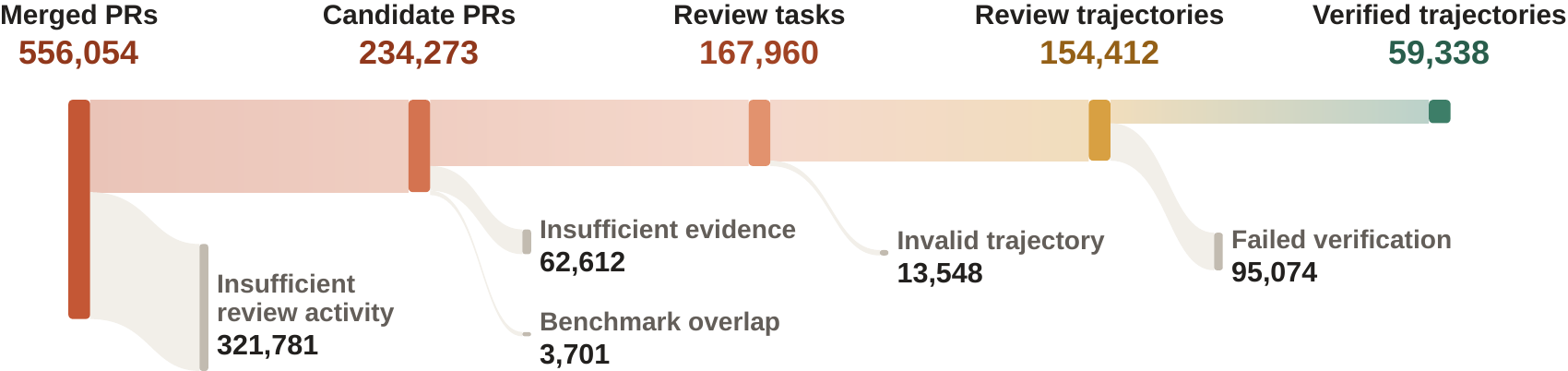}
\caption{LegoReview produces 168k review tasks and 60k verified
trajectories from 556k merged PRs. The flow shows how PRs and trajectories
are retained or excluded at each construction and verification stage.}
\label{fig:construction-yield}
\end{figure}

From 556k merged PRs, LegoReview constructs 168k review tasks from 13k repositories across eight programming languages (Figure~\ref{fig:construction-yield}). Of the 154k teacher trajectories, 60k pass verification and training-format checks. Appendix~\ref{sec:dataset-statistics} provides detailed statistics.

\subsection{Review Tasks and Reference Findings}
\label{sec:dataset-composition}
\label{sec:instance-analysis}
\label{sec:reference-audit}

The dataset contains 141k defect tasks and 27k clean tasks. Changes span a
median of five files and 143 lines, with 90th percentiles of 14 files and
632 lines. These tasks require reviewing changes across files in their
repository context.
The defect tasks contain 558k reference findings covering maintainability,
correctness, design, documentation, testing, performance, security, and
style. High-priority findings
(P0/P1) account for 32.4\% of references, and low-priority findings (P2/P3)
for 67.6\%. Based on PR history, 78.2\% are labeled \textit{supported}, 7.4\%
\textit{opposed}, and 14.4\% \textit{uncertain}.

\paragraph{Faithfulness to PR history.} The curated references accurately reflect the reviewers' original findings and their subsequent treatment in the PR (Table~\ref{tab:instance-audit}). We audit 100 randomly sampled defect PRs in two passes. GPT-5.6-Sol audits each reference against the code and the PR history, and a human reviews every judgment and adjudicates the invalid and unresolved ones against the source discussions and revision diffs. Among the 122 supported high-priority findings in the sample, 99.2\% preserve the original claim, 98.4\% have a label consistent with the PR history, and 98.3\% apply to the code version reviewed by the teacher. The references thus give the verifier findings grounded in the original reviews.

\paragraph{Technical validity.} Reference labels also reflect whether the reported problems hold in the code. The audit judges the technical validity of 367 reference findings from 100 defect PRs. Among decided judgments, 91.2\% of supported findings are valid. Supported high-priority findings reach 94.9\%, while 84.9\% of all reference findings are valid. An audit of 100 opposed findings finds 31\% technically valid: 27\% are nits and 4\% are defects. The difference between supported and opposed findings shows how PR history provides a useful signal for verification.

\begin{table}[!htbp]
\centering
\caption{Reference audit of 100 defect PRs. Left: faithfulness of supported
high-priority findings to the original claims, PR history, and review
snapshot. Right: technical validity by label and priority, with opposed
findings drawn from a separate audit of 100 findings. Rates are over
decided judgments.}
\label{tab:instance-audit}
\small
\begingroup
\setlength{\tabcolsep}{3pt}
\begin{minipage}[t]{0.48\linewidth}
\begin{tabular*}{\linewidth}{@{\extracolsep{\fill}}lr@{}}
\toprule
\textbf{Faithfulness to PR history} & \textbf{\%} \\
\midrule
Claim preserved & 99.2 \\
Reference label correct & 98.4 \\
Applies to the review snapshot & 98.3 \\
Claim preserved and applicable & 97.5 \\
\bottomrule
\end{tabular*}
\end{minipage}\hfill
\begin{minipage}[t]{0.48\linewidth}
\begin{tabular*}{\linewidth}{@{\extracolsep{\fill}}lr@{}}
\toprule
\textbf{Technical validity of findings} & \textbf{\%} \\
\midrule
Opposed & 31.0 \\
Supported & 91.2 \\
Supported high-priority & 94.9 \\
\textbf{All reference findings} & \textbf{84.9} \\
\bottomrule
\end{tabular*}
\end{minipage}
\endgroup
\end{table}

\begin{table}[!htbp]
\centering
\caption{Trajectory audit. Left: weighted mean per-report coverage (\%) of
valid supported high-priority findings across 100 defect reports,
excluding reports without valid references. Low, Medium, and High denote
verifier scores 0--3, 4--7, and 8--10. Right: technical validity of
94 unmatched findings from 34 retained reports.}
\label{tab:trajectory-analysis}
\small
\begingroup
\setlength{\tabcolsep}{3pt}
\begin{minipage}[t]{0.48\linewidth}
\begin{tabular*}{\linewidth}{@{\extracolsep{\fill}}lr@{}}
\toprule
\textbf{Review reports} & \textbf{Audited coverage (\%)} \\
\midrule
Low & 5.9 \\
Medium & 61.3 \\
High & 100.0 \\
\textbf{Overall} & \textbf{69.1} \\
\bottomrule
\end{tabular*}
\end{minipage}\hfill
\begin{minipage}[t]{0.48\linewidth}
\begin{tabular*}{\linewidth}{@{\extracolsep{\fill}}lr@{}}
\toprule
\textbf{Unmatched findings} & \textbf{Count} \\
\midrule
Valid defects & 51 \\
Valid grounded improvements & 39 \\
Invalid & 4 \\
\textbf{Total} & \textbf{94} \\
\bottomrule
\end{tabular*}
\end{minipage}
\endgroup
\end{table}

\subsection{Review Trajectories and Verification}
\label{sec:trajectory-analysis}
\label{sec:verifier-validation}

The verified set contains 45.8k \textit{defect trajectories} and 13.6k \textit{clean trajectories} (Figure~\ref{fig:teaser}). The retained trajectories contain a median of three findings per report and have a median length of 79k tokens, with the 90th percentile at 133k tokens. Together, these trajectories support training reviewers to identify multiple issues and distinguish defect from clean changes in long repository contexts.

\paragraph{Reference recovery.} High-scoring trajectories recover all the key reference findings in the audit (Table~\ref{tab:trajectory-analysis}). We audit 100 randomly sampled defect reports. A capable model, GPT-5.6-Sol, checks the verifier's matches and the technical validity of the references, and a human adjudicates disputed cases. The audited coverage rises from 5.9\% for Low to 61.3\% for Medium and 100.0\% for High. The verifier score therefore clearly distinguishes trajectories by their coverage of key findings, enabling the selection of higher-quality reviews.

\paragraph{Unmatched findings.} Retained reports also identify valid problems beyond the reference findings. Among 34 retained reports with unmatched findings, 90 of 94 unmatched findings (95.7\%) are valid, comprising 51 substantive defects and 39 grounded improvements. These trajectories expand the training set and enrich the review context beyond the PR-derived references.

%

\section{Training Experiments}
\label{sec:scale}
\label{sec:experiments}

\subsection{Experimental Setup}
\label{sec:evaluation-metrics}
\label{sec:training-setup}

\paragraph{Benchmarks.}
We evaluate reviewers on Martian Code Review Bench~\citep{martian} and \legobench{}. Martian contains 50 PRs from five repositories, with 173 human review comments as references, and has no clean tasks. However, evaluating a reviewer requires both defect and clean tasks across a diverse set of repositories. We therefore further construct \legobench{}, which contains 64 defect and 11 clean tasks from 46 repositories across eight languages. Its 430 ground-truth (GT) findings are curated from GitHub review comments, supplemented by findings from separate reviews of the snapshots conducted without access to those comments. These reviews provide an additional source of findings based on the code. Each candidate is checked against the code. Retained findings undergo multi-model re-review with reproduction attempts, and an expert reviewed all 75 tasks and confirmed the clean ones. Benchmark repositories are excluded from training. Appendix~\ref{sec:benchmark-construction} provides further details on \legobench{}.

\paragraph{Training \& Evaluation.}
All student models are fine-tuned from Qwen3.5-35B-A3B-Base using
the same full-parameter SFT recipe
(Appendix~\ref{sec:additional-training}). We evaluate all reviewers in OpenHands~\citep{openhands}, using the same prompt and tools as the teacher. Each run has a 512k-token context and a budget of 500 steps and 180 minutes. We evaluate each model three times on each benchmark. Following the Martian procedure~\citep{martian}, GPT-5.6-Sol matches generated findings to the benchmark references according to whether they describe the same underlying problem.

\paragraph{Metrics.}
We compute finding-level precision, recall, and F1 by pooling results across tasks and runs within each benchmark. To assess false alarms on clean changes, we also report Clean Rate, the proportion of runs on clean tasks that produce a valid report without high-priority findings.

\begin{table}[!tbp]
\centering
\caption{Training on our trajectories raises \legobench{} F1 from 5.7 to 56.1
while reaching a frontier-level Clean Rate. \legomodel{} is trained on 60k verified trajectories. Results (\%) pool three repeats.
Bold marks the best among the open-weight models ($\sim$30B).}
\label{tab:review-performance}
\small
\begingroup
\renewcommand{\tabularxcolumn}[1]{m{#1}}
\setlength{\tabcolsep}{3pt}
\begin{tabularx}{\linewidth}{@{}>{\columncolor{white}[0pt][\tabcolsep]}Xrrrrrr>{\columncolor{white}[\tabcolsep][0pt]}r@{}}
\toprule
& \multicolumn{4}{c}{\textbf{\legobench{}}} & \multicolumn{3}{c}{\textbf{Martian}} \\
\cmidrule(lr){2-5}\cmidrule(lr){6-8}
\textbf{Reviewer} & \textbf{Precision} & \textbf{Recall} & \textbf{F1} & \textbf{Clean Rate} & \textbf{Precision} & \textbf{Recall} & \textbf{F1} \\
\midrule
\rowcolor[HTML]{FAECE6}[0pt][\tabcolsep]
\multicolumn{8}{@{}l}{\textbf{Frontier models}} \\
Fable 5.1 & 61.7 & 75.9 & 68.1 & 90.9 & 33.4 & 70.1 & 45.2 \\
Opus 5 & 51.4 & 81.2 & 63.0 & 84.8 & 28.4 & 71.1 & 40.5 \\
GLM-5.3 & 64.1 & 72.6 & 68.1 & 90.9 & 37.3 & 65.1 & 47.4 \\
GLM-5.3-Flash (teacher) & 63.9 & 65.8 & 64.9 & 93.9 & 39.7 & 63.0 & 48.7 \\
DeepSeek-V4-Pro & 68.1 & 56.1 & 61.5 & 84.8 & 43.8 & 63.0 & 51.7 \\
DeepSeek-V4-Flash & 78.2 & 49.1 & 60.4 & 90.9 & 51.2 & 53.8 & 52.4 \\
\midrule
\rowcolor[HTML]{EAF5F1}[0pt][\tabcolsep]
\multicolumn{8}{@{}l}{\textbf{Open-weight models ($\sim$30B)}} \\
Gemma 4-31B-it & 62.4 & 10.3 & 17.7 & 78.8 & \textbf{45.0} & 17.2 & 24.8 \\
Qwen3.5-35B-A3B & 41.4 & 17.3 & 24.4 & 42.4 & 32.0 & 27.2 & 29.4 \\
Qwen3.5-35B-A3B-Base (base model) & 23.5 & 3.3 & 5.7 & 3.0 & 9.4 & 1.9 & 3.2 \\
\legomodel{} (Ours) & \textbf{62.5} & \textbf{50.9} & \textbf{56.1} & \textbf{90.9} & 37.2 & \textbf{51.1} & \textbf{43.1} \\
\bottomrule
\end{tabularx}
\endgroup
\end{table}

\subsection{Main Results}
\label{sec:review-performance}

\paragraph{Review performance.}
Training on 60k verified trajectories substantially improves review performance (Table~\ref{tab:review-performance}). On \legobench{}, \legomodel{} reaches 56.1 F1, compared with 5.7 for the base model and 24.4 for the instruction-tuned model. Clean Rate rises to 90.9\%, from 3.0\% and 42.4\%, respectively. The gains extend to Martian, where \legomodel{} reaches 43.1 F1, compared with 3.2 for the base model and 29.4 for the instruction-tuned model. Recall reaches 51.1, nearly double the instruction-tuned model's 27.2. These results show that trajectories constructed from PR histories can train open reviewers to detect defects and recognize clean changes. On \legobench{}, the trained reviewer approaches the teacher in precision (62.5 versus 63.9) but trails in recall (50.9 versus 65.8). It recovers an average of 3.4 GT findings per defect task, compared with 4.4 for the teacher; tasks contain 6.7 GT findings on average. This gap highlights the value of finding-level verification for selecting trajectories that recover more findings within each change.

The two benchmarks differ in their rankings within the GLM and DeepSeek model families. On \legobench{}, GLM-5.3 and DeepSeek-V4-Pro achieve higher F1 than their Flash counterparts, while the ordering is reversed on Martian. This ordering on \legobench{} is consistent with expected differences in model capability. Together with its clean tasks and broader repository coverage, it motivates our use of \legobench{} as the primary benchmark for the following comparisons.

\paragraph{Scaling with verified data.}
\label{sec:training}
\label{sec:training-scale}

\begin{figure}[!tbp]
\centering
\includegraphics[width=\linewidth]{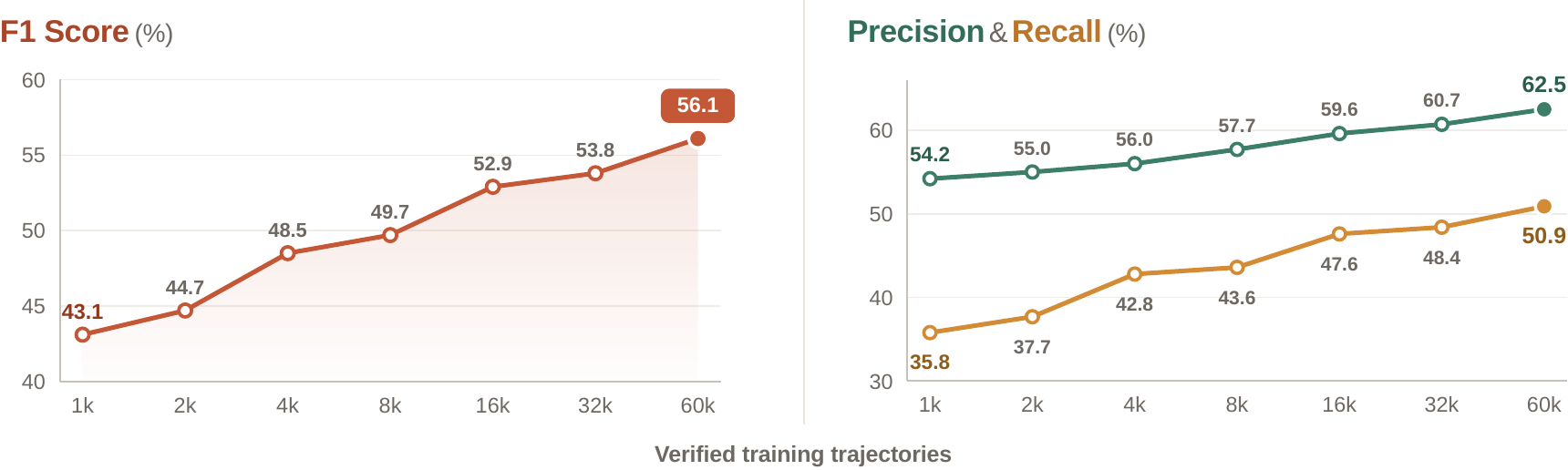}
\caption{Review capability continues to improve with verified data through 60k
trajectories. F1, precision, and recall on \legobench{} across seven training scales.}
\label{fig:scaling}
\label{fig:training-effects}
\end{figure}

Review performance continues to improve as the amount of verified data increases (Figure~\ref{fig:scaling}). From 1k to 60k trajectories, F1 rises from 43.1 to 56.1, with gains at every evaluated scale. The benefit persists at larger scales: increasing the training set from 16k to 60k raises F1 from 52.9 to 56.1. Recall rises from 35.8 to 50.9, closing roughly half of the initial recall gap to the teacher, while precision increases from 54.2 to 62.5. These gains demonstrate that PR histories provide an effective verification signal for scaling training toward stronger open reviewers.

\begin{table}[!tbp]
\centering
\caption{Joint coding and review training improves Qwen3.6-27B's task-resolution rates (\%) before and after self-review and revision.}
\label{tab:joint-training}
\small
\vspace{-3mm}
\begingroup
\setlength{\tabcolsep}{3pt}
\begin{tabularx}{.8\linewidth}{@{}>{\raggedright\arraybackslash}X*{4}{>{\centering\arraybackslash}X}@{}}
\toprule
& \multicolumn{2}{c}{\textbf{SWE-bench Pro V2 Hard}} & \multicolumn{2}{c}{\textbf{DeepSWE}} \\
\cmidrule(lr){2-3}\cmidrule(lr){4-5}
\textbf{Training data} & \textbf{Score} & \textbf{After revision} & \textbf{Score} & \textbf{After revision} \\
\midrule
Base & 45.1 & 43.1 & 4.4 & 8.8 \\
Review & 64.7 & 66.7 & 8.8 & 18.6 \\
Coding & 62.8 & 64.7 & 26.5 & 26.5 \\
Mix & \textbf{70.6} & \textbf{74.5} & \textbf{31.9} & \textbf{34.5} \\
\bottomrule
\end{tabularx}
\endgroup
\end{table}

\subsection{Joint Training for Coding and Review}
\label{sec:joint-training-issue-resolution}
We next investigate whether combining review trajectories with coding trajectories can train a single model that is better at both generating and reviewing patches. We fine-tune Qwen3.6-27B on 1k coding trajectories (Coding), 1k review trajectories (Review), and a mixture of the two (Mix). We evaluate the resulting models on DeepSWE and SWE-bench Pro V2 Hard, where each model first generates a patch, then reviews and revises its own patch.

On DeepSWE, mixed training improves both initial implementation and the subsequent self-review and revision process (Table~\ref{tab:joint-training}). The mixed model raises the initial score from 26.5\% to 31.9\% over the coding-only model. After self-review and revision, the mixed-trained model further reaches 34.5\%, compared with 26.5\% for the coding-only model. On SWE-bench Pro V2 Hard, mixed training also raises the initial score from 62.8\% to 70.6\% and the post-revision score from 64.7\% to 74.5\%. These gains show that review trajectories strengthen both initial implementation and subsequent self-review and revision.

\begin{figure}[!tbp]
\centering
\includegraphics[width=\linewidth]{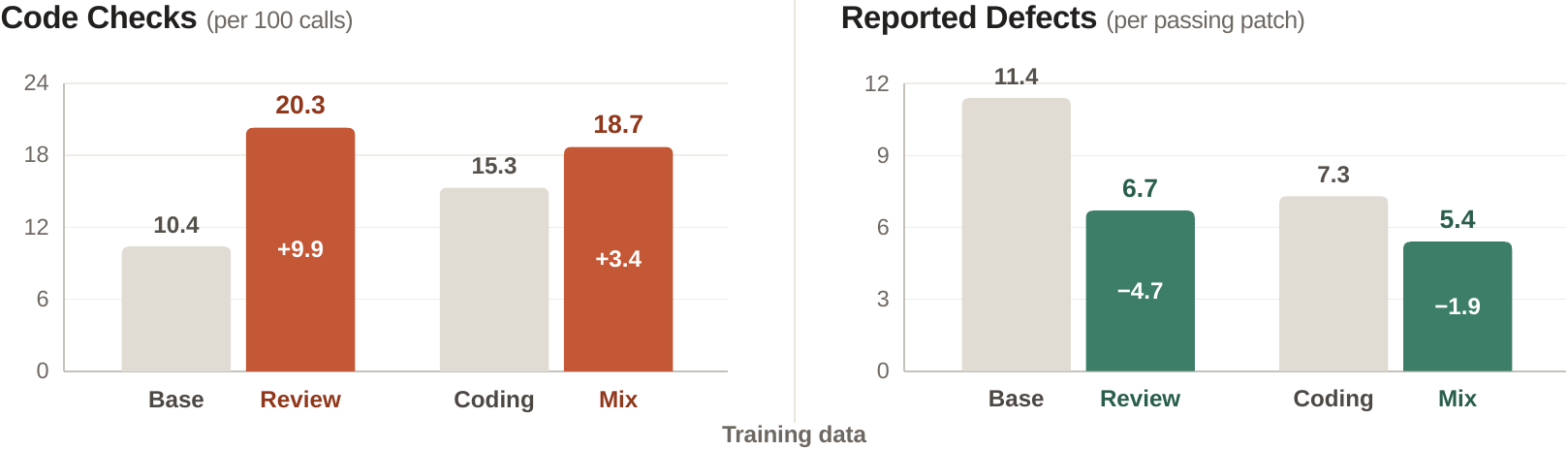}
\caption{Review training encourages more code checking and strengthens patch quality on DeepSWE. Code checks per 100 tool calls during initial implementation (left) and reported defects per test-passing patch (right).}
\label{fig:joint-training-behavior}
\end{figure}

\FloatBarrier
To understand the improvement in initial implementation, we examine how models check their own code during implementation and the quality of their resulting patches on DeepSWE (Figure~\ref{fig:joint-training-behavior}), measuring the frequency of code checks and using Claude Opus 5.5 to inspect test-passing patches. The mixed-trained model performs 18.7 code checks per 100 tool calls, compared with 15.3 for the coding-only model. Among test-passing patches, the mixed-trained model has 5.4 reported defects per patch, compared with 7.3 for the coding-only model. These results suggest that review trajectories encourage more code checking during implementation and lead to patches with fewer reported defects. We provide details of the analysis in Appendix~\ref{sec:joint-training-evaluation}.

\begin{table}[!tbp]
\centering
\caption{Task curation and finding-level verification yield more effective training trajectories. \legobench{} results (\%) at the 8k training scale. Task selection is compared without trajectory selection, and trajectory selection is evaluated on curated tasks.}
\label{tab:data-selection}
\small
\begingroup
\setlength{\tabcolsep}{4pt}
\begin{tabular*}{.9\linewidth}{@{\extracolsep{\fill}}lcccc@{}}
\toprule
\textbf{Selection method} & \textbf{Precision} & \textbf{Recall} & \textbf{F1} & \textbf{Clean Rate} \\
\midrule
\rowcolor[HTML]{FAECE6}[0pt][\tabcolsep]
\multicolumn{5}{@{}l}{\textbf{Task selection}} \\
Random tasks & 54.2 & 38.1 & 44.8 & 87.9 \\
Curated tasks & 55.6 & 40.0 & 46.5 & 90.9 \\
\midrule
\rowcolor[HTML]{EAF5F1}[0pt][\tabcolsep]
\multicolumn{5}{@{}l}{\textbf{Trajectory selection}} \\
Decision-level & 56.3 & 39.6 & 46.5 & 90.9 \\
Finding-level: Low & 54.7 & 37.8 & 44.7 & 90.9 \\
Finding-level: Medium & 55.4 & 41.9 & 47.7 & 90.9 \\
Finding-level: High & \textbf{57.7} & \textbf{43.6} & \textbf{49.7} & 90.9 \\
\bottomrule
\end{tabular*}
\endgroup
\end{table}

\subsection{Ablation Studies}
\label{sec:data-selection}
\label{sec:selection-effects}

We examine the contributions of task curation, finding-level trajectory
verification, and the proportion of clean trajectories.
Each comparison holds the number of training trajectories fixed.

\paragraph{Task curation.} 
Curating tasks improves the training value of review trajectories. At a fixed 8k training scale, randomly selected trajectories from curated tasks yield 46.5 F1 on \legobench{}, compared with 44.8 for unfiltered random tasks (Table~\ref{tab:data-selection}). Selecting PRs with meaningful review targets gives the teacher well-grounded review tasks, producing more informative trajectories for identifying substantive defects.

\paragraph{Finding-level verification.} 
The verifier further distinguishes useful training
trajectories within the curated pool. Reviewers trained on the Low, Medium,
and High score groups achieve 44.7, 47.7, and 49.7 F1, respectively, with
higher verifier scores corresponding to stronger downstream review performance.
At the 8k scale, the High group improves F1 by 3.2 points over both random
selection and decision-level verification. Compared with decision-level
verification, the resulting reviewer recovers more benchmark findings, with
recall rising from 39.6 to 43.6, while precision also improves and Clean Rate
remains at 90.9\%. As a review can reach the correct overall decision while
missing substantive defects, finding-level verification enables more precise
selection of high-quality training trajectories by distinguishing them
according to the findings they recover.

Behavioral analysis further shows that reviewers trained on higher-scoring trajectories are better at recognizing defects in the code they inspect: recognition rises from 42.0\% to 50.5\% from Low to High, while code access remains comparable (Appendix~\ref{sec:behavior-quality}).

\paragraph{Clean trajectory mixing.}
\label{sec:clean-mixture}
Mixing clean trajectories into training reduces false
alarms on clean changes. We train on 1k trajectories, replacing 0\%, 10\%, 20\%,
or 40\% of verified defect trajectories with clean ones
(Table~\ref{tab:clean-mixture}). Without clean trajectories, the reviewer achieves a Clean Rate of 75.8\%. With only 10\% clean trajectories, Clean Rate rises to
87.9\% while recall remains nearly unchanged. At 20\%, Clean Rate reaches 90.9\%
and F1 peaks at 43.1\%. Clean examples thus teach the reviewer to recognize clean
changes while maintaining defect detection. We use 20\% clean data by default in
our training experiments.

\begin{table}[!tbp]
\centering
\caption{Clean trajectories reduce false alarms while maintaining defect
detection. \legobench{} results (\%) at 1k trajectories by clean
proportion. Bold marks the best per column.}
\label{tab:clean-mixture}
\small
\begingroup
\setlength{\tabcolsep}{4pt}
\begin{tabular*}{.8\linewidth}{@{\extracolsep{\fill}}ccccc@{}}
\toprule
\textbf{Clean data (\%)} & \textbf{Precision} & \textbf{Recall} & \textbf{F1} & \textbf{Clean Rate} \\
\midrule
0 & 52.8 & 34.0 & 41.3 & 75.8 \\
10 & 51.4 & 33.8 & 40.8 & 87.9 \\
20 & \textbf{54.2} & \textbf{35.8} & \textbf{43.1} & 90.9 \\
40 & 53.3 & 35.6 & 42.7 & \textbf{93.9} \\
\bottomrule
\end{tabular*}
\endgroup
\end{table}%

\section{Related Work}
\label{sec:related}

\paragraph{Scalable Data Construction for Software Agents.}
Data pipelines for coding agents construct tasks at scale from real
repositories, using executable tests to check the resulting code. In issue
resolution, the tests added by the fixing PR verify a
patch~\citep{swerebench,swerebenchv2}. SWE-smith and SWE-Lego fine-tune
on passing trajectories, with performance rising as the data
grows~\citep{swesmith,swelego}. In feature implementation, the tests
developers wrote for the new feature verify it~\citep{feabench}.
SWE-Dev builds 14k such tasks and trains on them~\citep{swedev}. In whole-repository construction, an agent builds
an entire project from its documentation, and executable tests over the
finished project verify the result~\citep{nl2repo,programbench}. DeNovoSWE builds 5k of
them from real repositories and fine-tunes on trajectories filtered by
test pass rate~\citep{denovoswe}. Code review, however, has no general
test-based verifier for its open-ended findings. LegoReview uses PR
histories to supply a finding-level verification signal for review tasks
and teacher trajectories.

\paragraph{Code Review Models, Data, and Evaluation.}
Prior work trains review models on human comments~\citep{codereviewer,coral},
while studies of review data identify noisy comments and misalignment
between comments and code changes~\citep{toonoisy,rethinkingcr}. To select
more useful supervision, MelcotCR uses subsequent code changes to identify
comments that led to fixes~\citep{melcotcr}. For agentic review, SWE-Review
filters training trajectories by whether their accept-or-reject decisions
agree with test outcomes~\citep{swereview}. Review benchmarks use references
from human comments~\citep{sweprbench,martian}, PR timelines~\citep{swrbench},
expert-verified issues~\citep{aacrbench}, or executable tests~\citep{ccrab}.
LegoReview uses PR histories to construct reference findings labeled by how
participants handled them and aligned with the reviewed snapshot. These
references support finding-level verification of agentic review trajectories,
rewarding recovery of supported findings and penalizing the inclusion of opposed
findings.
%


\section{Conclusion}
\label{sec:conclusion}

We introduced LegoReview, a pipeline for scaling review-agent training
with verification from PR histories. It turns merged PRs into review
tasks and snapshot-aligned reference findings, then uses finding-level
verification to select teacher trajectories. From 556k merged PRs, we
constructed \legotask{} with 168k review tasks across eight languages and
\legotraj{} with 60k verified trajectories. Training on these trajectories
brings \legomodel{} to 56.1 F1 on our proposed \legobench{}, compared with
43.1 when training on 1k. Beyond scale, the selection and composition of
training data also matter: finding-level verification outperforms
decision-level verification at a fixed 8k training budget, while clean
examples reduce false alarms. Together, these results establish PR histories
as a scalable source of finding-level verification for training review agents.
%


\bibliographystyle{plainnat}
\bibliography{references}

\clearpage
\appendix
\raggedbottom
\makeatletter
\setlength{\@fptop}{0pt}
\makeatother
\begingroup
\setlength{\intextsep}{8pt plus 2pt minus 2pt}
\captionsetup{skip=8pt}
\section{Data Construction Details}
\label{sec:data-construction-details}
\label{sec:instance-curation-details}

The curation agent processes each PR in one session, reading its episode,
snapshot diffs, and available commit diffs. Each snapshot diff shows the
full change from the merge base. For clean candidates, the agent also
reads collected post-merge Issues and reverts.

\subsection{Finding Priorities}

The agent assigns priority from the finding's claim and code context
using Table~\ref{tab:reference-priorities}. How a request is phrased and
how it is answered do not determine priority.

\begin{table}[b]
\centering
\caption{Priority definitions used during review reference curation.}
\label{tab:reference-priorities}
\small
\setlength{\tabcolsep}{5pt}
\begin{tabular*}{\linewidth}{@{\extracolsep{\fill}}p{0.12\linewidth}p{0.83\linewidth}@{}}
\toprule
\textbf{Priority} & \textbf{Definition} \\
\midrule
P0 & A problem whose merge would cause a failure, such as a crash, wrong
result, data loss or corruption, security vulnerability, build failure,
or failing test. \\
P1 & A substantive problem to fix before merge, including errors in the
change's logic, missing edge-case or error handling, performance regressions,
untested behavior changes, API or design mistakes, and documentation that
would mislead users. \\
P2 & An improvement, such as clearer naming or documentation, improved
maintainability or test readability, reduced duplication, or an additional
test for behavior already covered. \\
P3 & A nit, style or personal preference, or a claim that identifies no
concrete problem. \\
\bottomrule
\end{tabular*}
\end{table}

\subsection{Evidence Categories and Checks}

The agent assigns one evidence category to each finding
(Table~\ref{tab:reference-evidence}). A later resolution supersedes earlier
responses. When several supporting categories apply, a fix takes
precedence over a change request, which takes precedence over verbal
acceptance.

\begin{table}[b]
\centering
\caption{Evidence categories and their fixed mapping to reference labels.}
\label{tab:reference-evidence}
\small
\setlength{\tabcolsep}{5pt}
\begin{tabular*}{\linewidth}{@{\extracolsep{\fill}}p{0.17\linewidth}p{0.63\linewidth}p{0.14\linewidth}@{}}
\toprule
\textbf{Category} & \textbf{Required evidence} & \textbf{Label} \\
\midrule
Acceptance & A quotation in which the PR author or a maintainer
other than the finding's author explicitly accepts it or states that it
has been handled. A commitment to address it in a follow-up also qualifies.
& \texttt{supported} \\
Change request & The review containing the original comment
requests changes; the evidence cites that review's state.
& \texttt{supported} \\
Fix & A later commit or snapshot diff addresses the finding;
the evidence cites the version, file path, and an added or removed line.
& \texttt{supported} \\
Withdrawal & A quotation in which the participant who raised
the finding explicitly retracts it. & \texttt{opposed} \\
Rejection & A quotation in which the PR author or a maintainer
other than the finding's author explicitly rejects it or its premise,
and the PR proceeds without the requested change. & \texttt{opposed} \\
Unclear & Evidence is absent or conflicting, or the code needed to
determine the outcome is unavailable. & \texttt{uncertain} \\
\bottomrule
\end{tabular*}
\end{table}

A deterministic checker verifies message coverage, cited evidence,
participant roles, and event order against the episode. It also checks
that each version assignment names a supplied snapshot or commit, or
marks the finding's origin as pre-existing or unknown. Outputs that pass
these checks receive the fixed reference label for their evidence category.

\subsection{Dataset Statistics}
\label{sec:dataset-statistics}
\textbf{LegoReview combines broad repository coverage with review tasks that require examining changes across multiple files} (Table~\ref{tab:dataset-overview-full}). The 168k tasks span 13k repositories across eight programming languages, with an average of 7.1 changed files and 254.5 changed lines per task. The 558k reference findings cover maintainability, correctness, design, testing, and documentation. Defect tasks contain 3.1 supported findings on average, providing multiple concerns within the same change. These tasks call for inspecting code in its repository context and identifying individual problems across a range of review concerns.

\textbf{The trajectories capture extended review processes in long repository contexts.} Of the 154k released trajectories, 60k are retained after verification, corresponding to a verified share of 38.4\%. The verified set spans 9,836 repositories and has a median of 53 assistant turns and 79k context tokens. Reports contain an average of 4.3 findings on defect tasks and 1.6 on clean tasks. These trajectories provide training examples of identifying multiple issues and accepting clean changes with lower-priority feedback, preserving the interactions that lead to the final review report.

\begin{table}[t]
\centering
\caption{Full statistics of the review tasks, reference findings,
and review trajectories. Repository counts, findings per report,
and assistant turns in the trajectory block describe verified trajectories.}
\label{tab:dataset-overview-full}
\small
\begingroup
\setlength{\tabcolsep}{4pt}
\begin{tabular*}{.9\linewidth}{@{\extracolsep{\fill}}lccc@{}}
\toprule
\textbf{Review tasks} & \textbf{Defect} & \textbf{Clean} & \textbf{All} \\
\cmidrule(lr){2-4}
Tasks & 140,859 & 27,101 & 167,960 \\
Repositories & 12,651 & 4,402 & 12,891 \\
Avg.\ files / lines changed & 7.1 / 266.1 & 7.0 / 194.2 & 7.1 / 254.5 \\
\midrule\addlinespace[2pt]
\textbf{Reference findings (defect)} & \textbf{Supported} & \textbf{Opposed} & \textbf{Uncertain} \\
\cmidrule(lr){2-4}
Findings & 436,551 & 41,169 & 80,464 \\
Tasks with $\geq$ 1 & 140,859 & 29,068 & 42,216 \\
Avg.\ per task & 3.1 & 0.3 & 0.6 \\
High-priority findings & 149,088 & 6,960 & 15,793 \\
Tasks with $\geq$ 1 high-priority & 86,388 & 6,307 & 12,144 \\
\midrule\addlinespace[2pt]
\textbf{Review trajectories} & \textbf{Defect} & \textbf{Clean} & \textbf{All} \\
\cmidrule(lr){2-4}
Released trajectories & 130,260 & 24,152 & 154,412 \\
Verified trajectories & 45,775 & 13,563 & 59,338 \\
Verified share of release (\%) & 35.1 & 56.2 & 38.4 \\
Repositories & 9,487 & 3,225 & 9,836 \\
Avg.\ findings per report & 4.3 & 1.6 & 3.7 \\
Median assistant turns & 53 & 50 & 53 \\
Median context tokens & 81,317 & 69,499 & 78,868 \\
\bottomrule
\end{tabular*}
\endgroup
\end{table}
\subsection{Decision-Level and Finding-Level Verification}
\label{sec:problem}

Decision-level verification can retain reports that miss supported
high-priority findings or raise opposed findings. It checks whether the
overall review decision agrees with the expected decision. SWE-Review
uses this criterion for its default training trajectories, retaining
reviews that approve resolving patches or request changes on unresolved
ones~\citep{swereview}.

Figure~\ref{fig:case} compares the two methods on a report from
\texttt{logstash-logback-encoder} PR~\#649. The report's
\texttt{patch is incorrect} decision matches the expected decision for
this defect task, so decision-level verification would retain the
trajectory. Its first finding raises a concern about unbounded retries
and backoff. The corresponding reference is labeled \texttt{opposed}
because the PR author explained that retries were intentional and that
\texttt{openSocket()} already implemented backoff. Finding-level
verification matches this finding to the opposed reference and
identifies two missed supported P1 findings: logging the cause of an
encoder exception and the exception that triggered a disconnection.
The unmatched second finding is neutral in scoring. The verifier assigns
the report 2/10, below the retention threshold of 8.

\begin{figure}[t]
\centering
\includegraphics[width=0.75\linewidth]{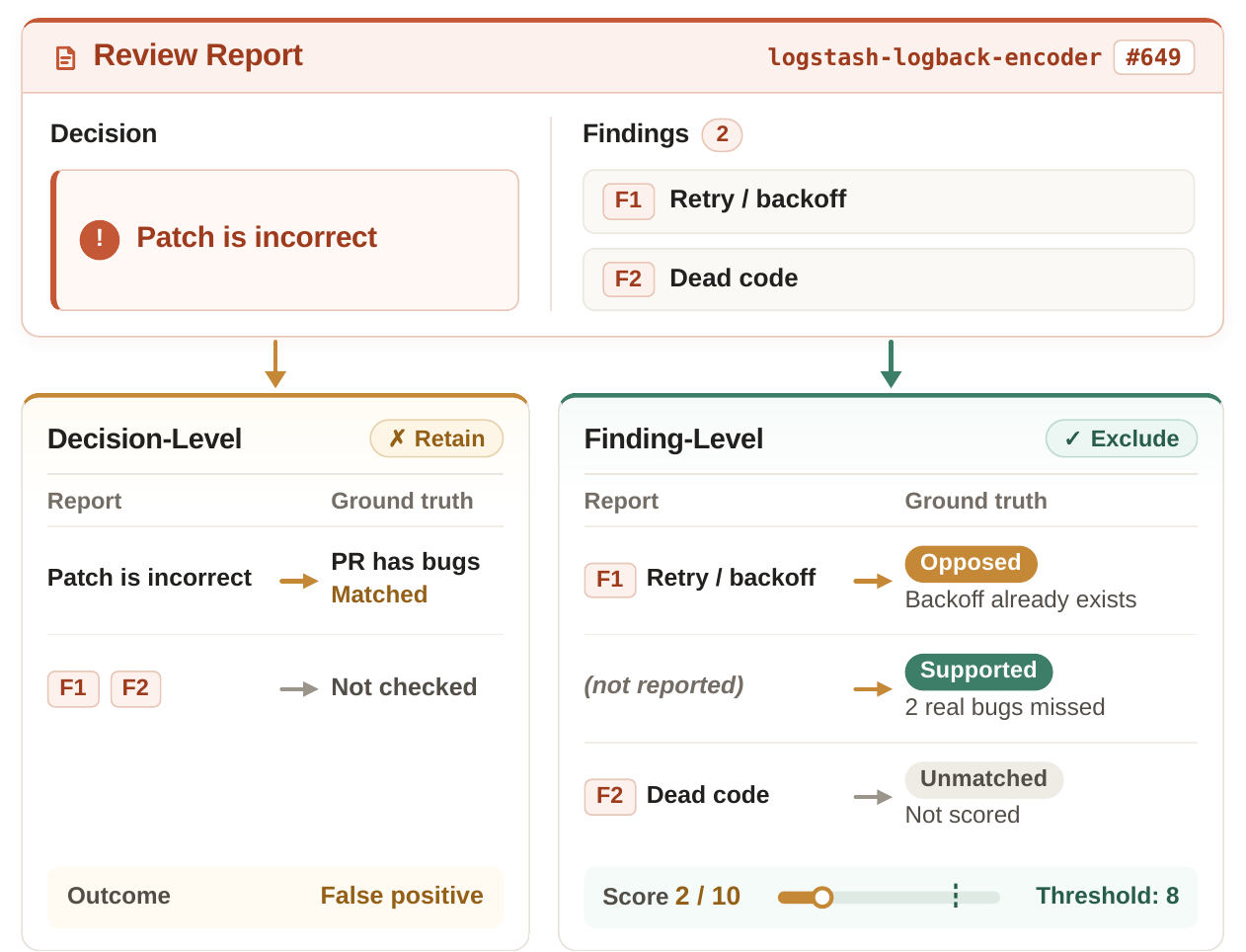}
\caption{Finding-level verification excludes a trajectory that decision-level
verification retains. Left: a correct overall decision leads to retention without
checking individual findings. Right: an opposed finding and two missed supported
P1 defects yield a score of 2/10, below the threshold of 8. Finding descriptions
are abbreviated.}
\label{fig:case}
\end{figure}
\endgroup

\section{Benchmark Details}
\label{sec:benchmark-construction}

\begin{figure}[t]
\centering
\includegraphics[width=\linewidth]{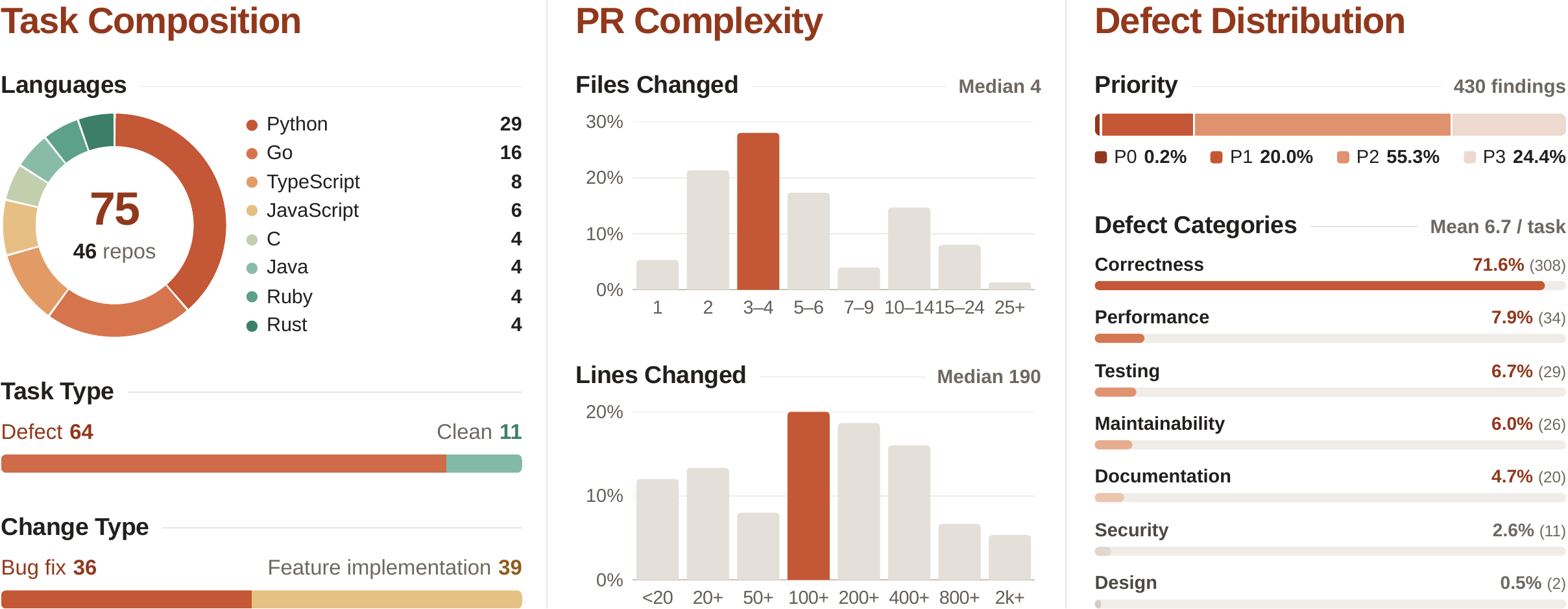}
\caption{LegoReview-Bench covers changes of varying sizes, with multiple GT findings in most defect tasks. Left: task languages, types, and change purposes. Middle: distributions of files and lines changed per task. Right: priority and defect-category distributions of GT findings.}
\label{fig:benchmark-profile}
\end{figure}

\subsection{Benchmark Construction and Composition}

\textbf{Task selection.} We select pull requests from repositories represented in SWE-bench Verified and Multilingual~\citep{swebench}, SWE-bench Pro~\citep{swebenchpro}, and DeepSWE~\citep{deepswe}, across programming languages and development purposes, covering both bug fixes and feature implementations. To cover different review challenges, we consider changes that involve API and behavioral contracts, interactions across functions or components, and state- or timing-dependent behavior. For defect tasks, we select an early snapshot associated with review activity. For clean tasks, we use the final snapshot before merging.

\textbf{GT construction.} We construct the benchmark GT findings from two sources: PR review comments and separate code reviews of the selected snapshot. We first examine the PR review comments to identify reported problems that are present in the code. We then conduct separate reviews of the snapshot using GPT-5.6-Sol and Claude Opus 5 without access to the original comments. These reviews provide additional findings for the same change. We compare and consolidate findings that describe the same underlying problem, then check each candidate against the bound code for its triggering conditions, consequences, and relationship to the change. GPT-6-Astra and Fable 5 further scrutinize the findings through code analysis and targeted reproduction. An expert audits both defect and clean tasks across all 75 PRs to strengthen the accuracy of the GT findings and clean-task labels.

\textbf{Benchmark composition.} The resulting \legobench{} contains 75 tasks from 46 repositories across eight programming languages, including 64 defect tasks and 11 clean tasks (Figure~\ref{fig:benchmark-profile}). Its changes typically span multiple files, with a median of four files and 190 lines changed per task. The defect tasks contain 6.7 GT findings on average, and 87.5\% contain multiple findings, posing a challenge for comprehensive finding recovery.

\begingroup
\section{Behavioral Analysis}
\label{sec:review-behavior}
\suppressfloats[t]

\subsection{Higher-Scoring Data Improve Defect Recognition}
\label{sec:behavior-quality}

We compare code access and defect recognition across reviewers trained on Low-, Medium-, and High-scoring trajectories. From Low to High, access to defect-containing code remains nearly unchanged, at 69.3\% and 69.5\%. Given access to the same code, defect recognition rises from 42.0\% to 50.5\% (Figure~\ref{fig:quality-recognition}). Thus, higher-scoring trajectories improve defect recognition without increasing code access.

\begin{figure}[t]
\centering
\includegraphics[width=\linewidth]{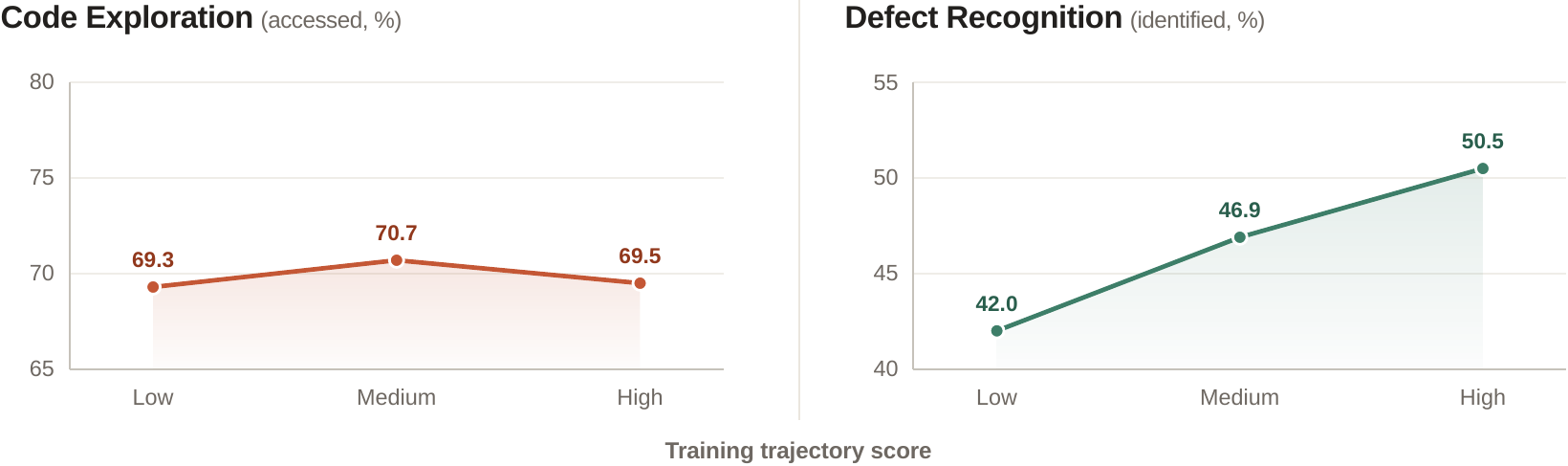}
\caption{Higher-scoring trajectories improve defect recognition at similar levels of code access. Left: proportion of GT findings whose associated code is accessed by each reviewer. Right: proportion of GT findings identified when their associated code is accessed by all compared reviewers.}
\label{fig:quality-recognition}
\end{figure}

\subsection{Consistency and Coverage across Review Runs}
\label{sec:behavior-repeat-stability}

Higher-quality trajectories improve both recognition consistency and coverage, with coverage gains concentrated in the High group. At the 8k training scale, the share of findings identified at least once is similar for Low and Medium (62.0\% and 62.3\%) and rises to 66.6\% for High. The share identified in all three runs also rises from 19.9\% to 27.9\% from Low to High. Scaling from 1k to 60k increases coverage from 58.7\% to 72.3\% and the share identified in all three runs from 20.4\% to 36.2\% (Figure~\ref{fig:repeat-stability}).

\begin{figure}[t]
\centering
\includegraphics[width=\linewidth]{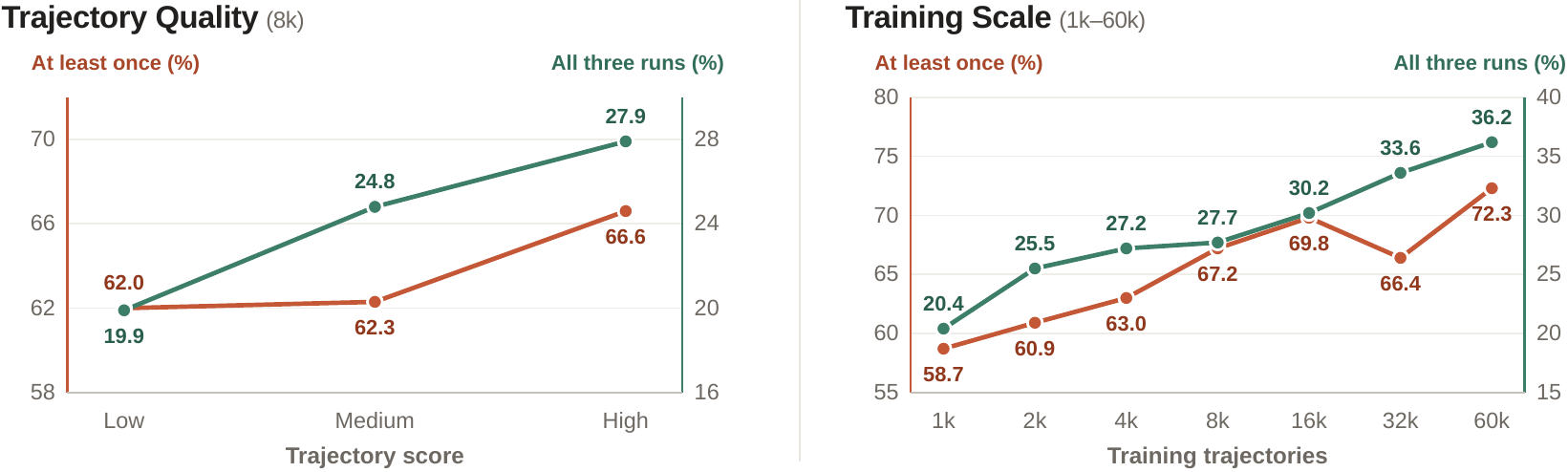}
\caption{Defect recognition across three evaluation runs. The left and right y-axes show the proportions of findings identified at least once and in all three runs, respectively.}
\label{fig:repeat-stability}
\end{figure}

\subsection{Clean Trajectories Reduce Feedback on Clean Changes}
\label{sec:behavior-clean}

Adding clean review trajectories improves reviewers' discrimination between clean
and defect changes. At a 20\% clean mixture, the mean number of findings on clean
tasks decreases from 0.7 to 0.5, a reduction of 35.3\%, while the mean on defect
tasks changes from 4.4 to 4.3, a reduction of 3.0\%
(Figure~\ref{fig:behavior-clean}, left). The reduction is concentrated on clean tasks,
while feedback on defect tasks remains largely unchanged.

At the level of individual reviews, clean trajectories reduce false alarms and
improve clean-change recognition. Across 33 clean-task runs, the number producing
no findings rises from 10 to 18, while those reporting high-priority findings
fall from 4 to 2 when the clean mixture increases from 0\% to 20\%
(Figure~\ref{fig:behavior-clean}, right). These results demonstrate the value of clean
trajectories for learning when to refrain from raising defects.

\begin{figure}[t]
\centering
\includegraphics[width=\linewidth]{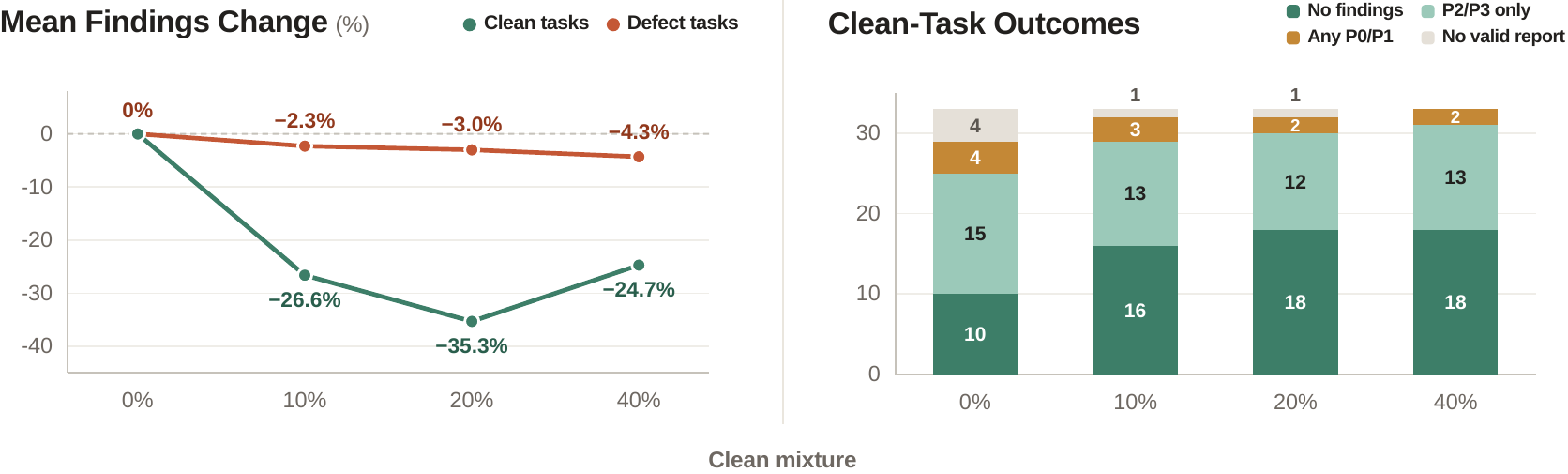}
\caption{Clean training trajectories improve discrimination between clean and defect
changes. Left: percentage change in mean findings for defect and clean tasks,
relative to each group's 0\% clean-mixture baseline. Right: outcomes of clean-task
reviews.}
\label{fig:behavior-clean}
\end{figure}

\subsection{Scaling Improves Defect Coverage}
\label{sec:behavior-scale}

Scaling improves how completely reviewers identify defects within a change.
From 1k to 60k, the proportion of defect-task reviews covering at least half of
the GT findings rises from 40.1\% to 62.5\%, while the proportion matching at
least one finding increases from 82.8\% to 90.1\%. Mean findings per report rise
modestly from 3.7 to 4.3 and plateau after 16k trajectories, while pooled
finding-level precision rises from 54.2\% to 62.5\%
(Figure~\ref{fig:behavior-scale}). These gains
indicate that additional training trajectories strengthen reviewers' ability
to identify multiple defects within a change.

\begin{figure}[t]
\centering
\includegraphics[width=\linewidth]{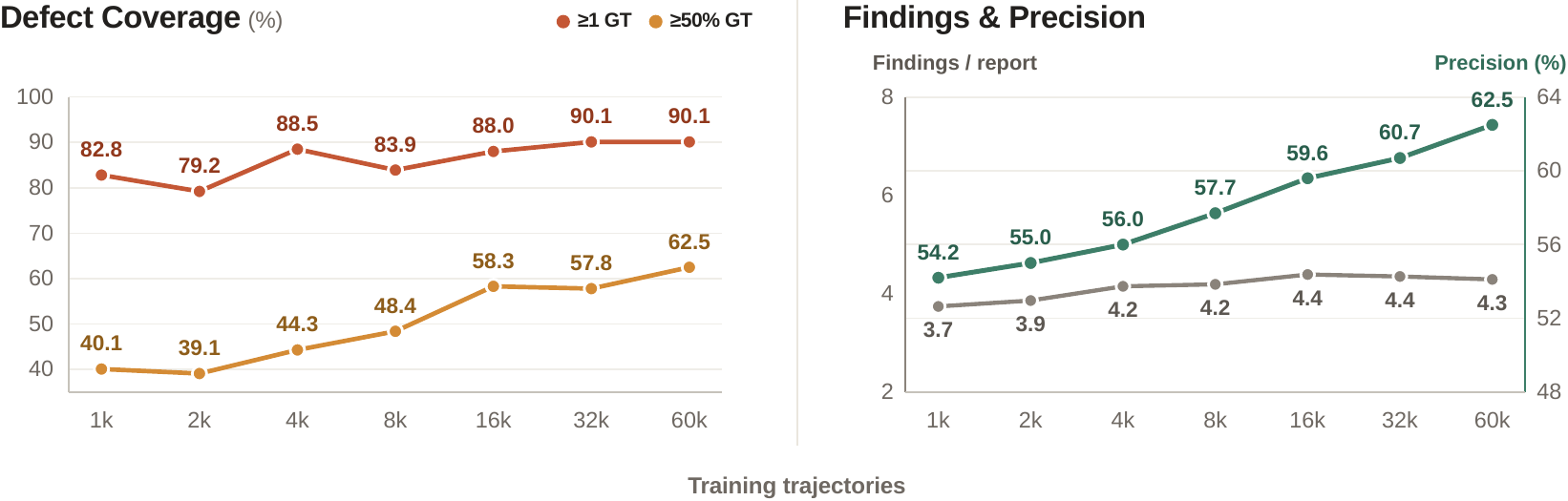}
\caption{Scaling improves both defect coverage and finding-level precision.
Left: proportions of defect-task reviews matching at least one or at least half
of the task's GT findings. Right: mean findings per valid report with complete
history (left y-axis) and pooled finding-level precision on \legobench{}
(right y-axis).}
\label{fig:behavior-scale}
\end{figure}

The improvement in defect coverage is accompanied by less review effort.
From 1k to 60k, mean tool calls decrease from 119.4 to 95.8, and mean final
context length decreases from 159.0k to 133.8k tokens
(Figure~\ref{fig:behavior-scale-effort}). These results suggest that training on
more trajectories strengthens review capability, enabling reviewers to identify
defects with fewer tool calls and shorter contexts.

\begin{figure}[t]
\centering
\includegraphics[width=\linewidth]{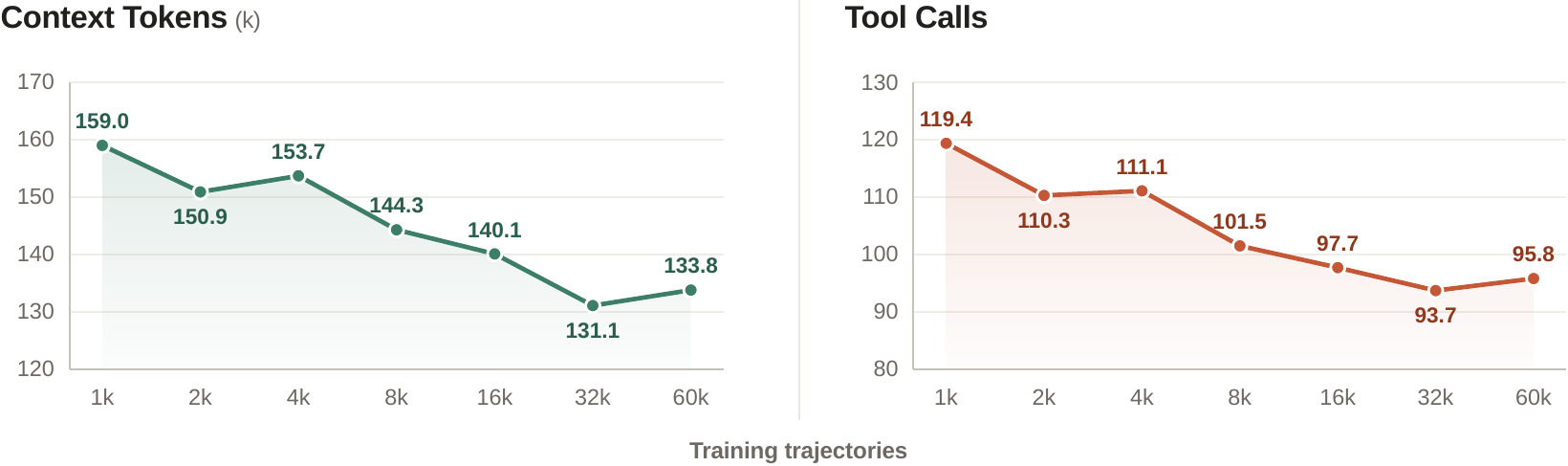}
\caption{More training trajectories enable reviewers to identify defects with fewer
tool calls and shorter contexts. Mean final context tokens (left) and tool calls
(right) across training scales.}
\label{fig:behavior-scale-effort}
\end{figure}

\subsection{Self-Review and Revision Behavior}
\label{sec:self-review-revision-behavior}

To understand the larger gains after review and revision, we compare how models assess and improve their own patches on DeepSWE (Figure~\ref{fig:joint-training-revision-behavior}). When their initial patches fail the tests, Mix identifies more patches as incorrect (20/25 vs. 14/25) than the coding-only model. After review, Mix runs more test commands (9.8 vs. 5.8) per task. These results suggest that review training strengthens problem recognition and encourages more active revision.

\begin{figure}[t]
\centering
\includegraphics[width=\linewidth]{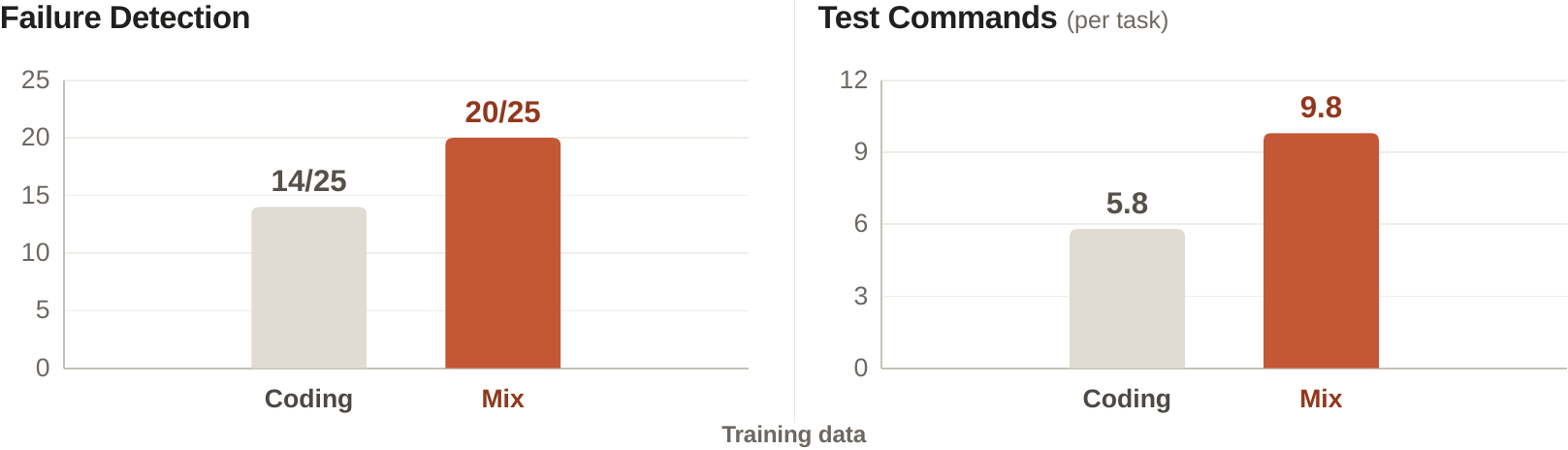}
\caption{Self-review and revision behavior on DeepSWE. The self-review comparison uses tasks where all compared models' initial patches fail the tests.}
\label{fig:joint-training-revision-behavior}
\end{figure}
\endgroup

\section{Training and Evaluation Details}
\label{sec:training-experiment-details}
\label{sec:additional-training}
\label{sec:additional-training-results}

\subsection{Reviewer Training Configuration}

All student models use the same SFT configuration
(Table~\ref{tab:training-config}). Before sampling trajectories, we exclude
repositories used by Martian~\citep{martian}, SWE-bench Verified and
Multilingual~\citep{swebench}, SWE-bench Pro~\citep{swebenchpro},
and DeepSWE~\citep{deepswe} from the training candidate pool.

\begin{table}[t]
\centering
\caption{Shared SFT configuration for all student runs.}
\label{tab:training-config}
\small
\begingroup
\setlength{\tabcolsep}{4pt}
\renewcommand{\arraystretch}{1.1}
\begin{tabularx}{.8\linewidth}{@{}l>{\raggedright\arraybackslash}X@{}}
\toprule
\textbf{Setting} & \textbf{Value} \\
\midrule
Initialization & Qwen3.5-35B-A3B-Base \\
Fine-tuning & Full SFT \\
Chat template & \texttt{qwen3\_5\_nothink} \\
Context length & 196,608 tokens (192k) \\
\addlinespace[2pt]
Global batch size & 64 \\
Learning rate & $5\times10^{-5}$ \\
Learning-rate schedule & Cosine decay \\
Warmup ratio & 0.1 \\
Weight decay & 0.01 \\
Gradient clipping & 1.0 \\
Precision & bfloat16 \\
\addlinespace[2pt]
Epochs / checkpoint & 3 / final epoch \\
Sampling / training / shuffle seed & 42 for each use \\
\bottomrule
\end{tabularx}
\endgroup
\end{table}
\subsection{Joint Training and Issue-Resolution Evaluation}
\label{sec:joint-training-evaluation}
We fine-tune Qwen3.6-27B using the same SFT recipe as in Section~\ref{sec:training-setup}. Coding trajectories are drawn from bug-fixing and feature-implementation tasks, where the agent modifies code to resolve an issue or add new functionality. Review trajectories are drawn from LegoReview-Traj, where the agent examines a code change and produces review findings and a review decision. We train the Coding and Review models on 1k trajectories of each type, and train Mix on the union of the two training sets.

We evaluate the models on DeepSWE and SWE-bench Pro V2 Hard. For each task, the model first generates a patch, then reviews and, if needed, revises its own patch. We report the fraction of tasks resolved by the initial patch and by the patch after review and revision.

To analyze coding behavior on DeepSWE, we count code and build checks in each initial trajectory, including source inspection, diff inspection, and build, static, or formatting checks. We report the average number of checks per 100 tool calls. To assess patch quality, Claude Opus 5.5 independently reviews the initial patches that pass the tests, and we report the average number of defects it identifies per patch.

\section{Prompts}
\label{sec:prompts}

{This appendix presents the prompts used for reference curation,
review generation, trajectory verification, and benchmark evaluation.}

\subsection{Reference Curation for Defect Tasks}
\label{sec:defect-curation-prompt}

{The curation agent turns PR review histories into reference findings with
priority and behavior-based labels. It reads the PR conversation and snapshot
and commit diffs to identify the problems raised in review and how they were
handled. The controller checks the agent's cited evidence and maps the identified
behaviors to reference labels. The prompt refers to reference findings as
\texttt{defects}.}

\begin{lstlisting}[style=paperprompt]
# Task

You are given one GitHub pull request as a conversation in `/workspace/input/pr.md`, and the code it changed as diff files under `/workspace/input/diffs/`. Read them and write one JSON object to `/workspace/result.json` describing what was raised, how much each thing matters, where it came from, and what happened to it.

## What the input contains

`pr.md` opens with a `## Contents` index giving the line number of every section. **Use it.** A file viewer truncates a large file without telling you which part it kept, so on anything long read by range rather than whole -- and if a read comes back marked as clipped, go back with ranges until you have seen all of it. A defect you never saw is the one mistake nothing downstream can catch.

- `### Snapshots` lists every version of the pull request that somebody reviewed, as `S1`, `S2`, ... in the order they were first reviewed; the final head is last. `diffs/S#.diff` is the pull request's **whole change** at that version, against its merge base -- so two snapshots can be compared file by file regardless of rebases. The commits in the episode are the final chain only; a commit `E###` may point at `diffs/E###.diff`, that commit's own change. Where the history was force-pushed, commits from before the push are not listed, and only the snapshot diffs show what changed between two versions. `- final chain: j/N` under a commit is its position on the final chain; a commit placed after the reviewed snapshot's commit is later than the review even when its date is earlier (rebases rewrite dates). A commit marked *merge commit* only brings upstream changes in and has no change of its own to cite.
- `M###` marks a message you must classify; `E###` marks an event you can cite. A review thread sits at the position of its first message with its replies nested. Under an inline comment, `- At:` gives the file, the line and the snapshot it was written against; `- Code:` says whether that line was added by the pull request, removed by it, or unchanged, and shows the end of the hunk the reviewer was looking at -- its last line is the commented line.
- `- Labels:` lists only labels that hold. `outdated` means the lines the comment anchors to were rewritten later -- by anything, a fix or a rebase or an unrelated edit -- so it tells you **where to look**, never what happened. `changes_requested` is the state of the review that carried the message.
- A diff marked *not collected* could not be fetched. That says nothing about what it contained; it is not evidence.

Read the diffs with `grep -n` on a file name or an identifier, then a short range around the hit; do not dump whole diff files. **Never run the same command twice.** A search that returns nothing is an answer -- the code is not there -- so change the query or move on; repeating it ends the session without a result.

Work in three steps, in order. The order is what keeps the judgements from contaminating each other.

## Step 1 -- classify every message, and extract what it raises

Read the chain from the top. For each `M###`, choose one:

- `defect` -- raises a concrete problem or requested change
- `other` -- everything else: a reply that only explains, accepts, rejects or reacts to something already raised; praise, thanks, acknowledgments; status, process, bot bookkeeping -- including requests about the pull request's mechanics: rebase, resolve merge conflicts, update the branch, re-run CI, change the title

Every `M###` in the document gets exactly one. A message you consider irrelevant is `other`, never an omission.

From each `defect` message extract what it asks for. One message can raise several things; several messages can raise the same thing -- both are expressed by the messages a defect lists in `from`. Merge defects that describe the same underlying issue, however differently worded; when you cannot tell, keep them apart.

For each defect record:

- `claim` -- one sentence in your own words, preserving the original's modality, conditions and scope. Never turn "may fail" into "fails".
- `category` -- one short word: `correctness`, `security`, `performance`, `maintainability`, `documentation`, `testing`, `design`, or your own.
- `priority` -- how much the problem itself matters, judged from the claim and the code it points at (the hunk under the comment; open the snapshot diff if you need more), **never from what happened to it afterwards**:
  - `P0` -- merging it would break something: crash, wrong result, data loss or corruption, security hole, build failure, failing tests.
  - `P1` -- a substantive problem that should be fixed before merge: a functional error in the pull request's own logic, however small (a condition, guard or check that is applied when it should not be or not applied when it should, an incomplete fix that leaves the case the pull request set out to handle unhandled), missing edge-case or error handling, performance regression, changed behaviour left untested, an API or design mistake, a documentation error that would mislead users.
  - `P2` -- an improvement worth making: maintainability, naming, comment or documentation accuracy, test readability, duplication, a micro-optimisation, an extra test case for behaviour that is already tested.
  - `P3` -- a nit, a style or personal preference, or a claim that points at no concrete problem at all. Priority is a property of the problem, not of how it was said: a question, a request for confirmation, a hedge or a blunt demand all get the priority of the underlying problem.
- `introduced_in` -- where the code the claim is about came from:
  - `pre_existing` -- it was in the repository before this pull request. The comment sits on an unchanged line and the claim is about that existing code, or the claim itself says the problem is pre-existing, unrelated to this change, or deferred to a follow-up. An unchanged line is **not** pre-existing when the problem is caused by this pull request's change -- a call site this change broke, a test that stopped testing anything once this change altered what it calls, a default this change made wrong: the line is old, the problem is new, and the answer is the version that introduced the change.
  - `S1` -- the pull request's change already contained it at the first reviewed snapshot. A comment on an added line of `S1` is this without opening anything.
  - `S2`, `S3`, ... or `E###` -- it was introduced only by that later snapshot or commit. For a comment written against `S2` or later: open `diffs/S1.diff` and look for the same file and code; if it is there, the answer is `S1`; if it is not, name the snapshot (or, where the commit diffs show it, the commit) that first contains it.
  - `unknown` -- you cannot tell, including when the diff you would need is not collected. A pull-request-level comment has no anchor; place it by its own words and the diffs, or say `unknown`.

## Step 2 -- for each defect, choose exactly one behaviour

Take each defect **one at a time** and sweep the whole chain for what happened to it -- separately, so that you look for evidence about *this* defect instead of attaching whatever you happened to read to whatever you were reading it for. Choose exactly one:

| behaviour | meaning | verdict |
|---|---|---|
| `accepted` | the PR author, or a maintainer (someone who reviewed, approved or merged this pull request), explicitly accepts it or states that it has been dealt with -- including "will do in a follow-up" | supported |
| `changes_requested` | the review that carried the source message requested changes (a printed label) | supported |
| `fixed` | a later commit or snapshot changes the code so that what was asked is addressed -- you read the diff | supported |
| `reviewer_conceded` | whoever raised it explicitly retracts or withdraws it | opposed |
| `disputed` | the PR author or a maintainer explicitly rejects it, or a premise of it, and the pull request goes on without it | opposed |
| `unclear` | nothing bears on it either way, the evidence conflicts, or the code you would need is not collected | uncertain |

Rules that settle the hard cases:

1. **`fixed` is read from a diff, never inferred.** Take the defect's file and snapshot from its `- At:` line. Open the commits after the source message (`diffs/E###.diff` for a later `E###`); where the history was force-pushed, compare `diffs/S#.diff` for the source snapshot with the next snapshot's or the final head's diff for that file. It is `fixed` when the later change addresses what was asked -- an applied `suggestion` block is the plainest case. Lines being rewritten is not enough: a rename, a rebase or an unrelated edit also rewrites lines. An `outdated` label and a commit message that mentions the review both only tell you where to look.
2. **Later supersedes earlier.** An author who pushes back and *then* does the work has accepted it, or fixed it if the diff shows it.
3. **`accepted`, `reviewer_conceded` and `disputed` are things people said**, and need a quote from an `E###` message: `accepted` from the PR author or a maintainer (someone who reviewed, approved or merged this pull request), `reviewer_conceded` from whoever raised the defect, `disputed` from the PR author or a maintainer -- and neither `accepted` nor `disputed` ever from the person who raised it. A commit, push, merge or resolved thread is not someone saying something.
4. **Answering is not accepting.** When the defect is really a question -- "should this use X?", "did the test run twice?" -- a reply that answers it has not agreed that anything needs changing. `disputed` needs an explicit refusal, or a statement that the code is right as it is; an explanation of intent that leaves the request open is `unclear`, however confident. The same goes for anything aimed at the pull request rather than at this defect: "thanks", "I fixed your comments", "I'm expecting a few regressions".
5. **A defect the PR author raised about their own change** cannot be `accepted` on the author's own word -- agreeing with oneself is not evidence. It is supported through `fixed`, `changes_requested`, or a maintainer's `accepted`; otherwise `unclear`.
6. **When more than one applies, take the one backed by code**, then the printed label, then words: `fixed` over `changes_requested` over `accepted`.

Cite one `event` and one `quote` for every choice except `unclear`:

- for the three spoken behaviours, `event` is the `E###` printed on the heading of the message whose words you quote (never its `M###`), and `quote` is those words copied character for character;
- for `changes_requested`, `event` is the review-submitted line or the source message carrying the label, and `quote` is `changes_requested`;
- for `fixed`, `event` is the commit `E###` or the snapshot `S#` whose diff shows the change -- when the change is visible only in a snapshot diff (after a force-push), cite the `S#`, never the push event -- `path` is a file that diff touches, and `quote` is one `+` or `-` line copied exactly from **that file's section of that diff file**, not from another commit's diff and not a context line. A `+` line that already stands in the reviewed snapshot's diff for that file is not a fix -- after a rebase the same change reappears in a later commit; quote what actually changed after the review, or choose `unclear`.

Add `why`, one short sentence. Every cited event must be later than every message the defect came from; a snapshot counts as later when it was first reviewed after them.

## Step 3 -- read it back

Write `/workspace/result.json`, then open both it and the document again and check what you wrote against it: every `M###` classified, every `from` ref real, every quote present verbatim where you said it was, every cited event later than the messages the defect came from, every `introduced_in` either `pre_existing`, `unknown`, or a snapshot or commit id printed in the document. Where you chose `unclear`, look once more at the diffs after the source message for a change to the file it names -- that is the one people most often miss.

Fix what does not hold, then stop.

## Output

**Write your answer to `/workspace/result.json`.** That file is the deliverable; nothing you say in the conversation is read. The input directory is read-only -- write nothing else, anywhere.

One JSON object, nothing else in the file.

```json
{
  "pr": "owner/repo#123",
  "messages": {"M001": "defect", "M002": "other", "M003": "other"},
  "defects": [
    {"from": ["M001", "M009"],
     "claim": "Handle empty input before reading item 0.",
     "category": "correctness",
     "priority": "P1", "introduced_in": "S1",
     "behavior": "fixed", "event": "E011", "path": "src/parse.py",
     "quote": "+    if not items:",
     "why": "E011 adds the empty-input guard the reviewer asked for."},
    {"from": ["M004"],
     "claim": "The helper could be renamed to say what it returns.",
     "category": "maintainability",
     "priority": "P2", "introduced_in": "pre_existing",
     "behavior": "accepted", "event": "E006",
     "quote": "Good point, I'll do that in a follow-up.",
     "why": "The author agreed and deferred it."}
  ]
}
```

`path` appears only with `fixed`. `event` and `quote` are omitted only for `unclear`. A pull request that raises nothing has an empty `defects` list -- a valid and common answer.
\end{lstlisting}

\subsection{Reference Curation for Clean Candidates}
\label{sec:clean-curation-prompt}

{For clean candidates, the curation agent checks whether the concerns raised
during review were resolved and whether post-merge issues report defects or the
PR was reverted. It also classifies reviewers' stances on the final head. The
controller combines these judgments with review states to determine whether the
candidate is retained as a clean task.}

\begin{lstlisting}[style=paperprompt]
# Task

You are given one GitHub pull request as a conversation in `/workspace/input/pr.md`, and the code it changed as diff files under `/workspace/input/diffs/`. It was approved at its final head and merged. Read them and write one JSON object to `/workspace/result.json` describing what was raised, how much each thing matters, where it came from, what happened to it, and what was said about the final head.

## What the input contains

`pr.md` opens with a `## Contents` index giving the line number of every section. **Use it.** A file viewer truncates a large file without telling you which part it kept, so on anything long read by range rather than whole -- and if a read comes back marked as clipped, go back with ranges until you have seen all of it.

- `### Snapshots` lists every version of the pull request that somebody reviewed, as `S1`, `S2`, ... in the order they were first reviewed; the final head is last. `diffs/S#.diff` is the pull request's **whole change** at that version, against its merge base -- so two snapshots can be compared file by file regardless of rebases. The commits in the episode are the final chain only; a commit `E###` may point at `diffs/E###.diff`, that commit's own change. Where the history was force-pushed, commits from before the push are not listed, and only the snapshot diffs show what changed between two versions. `- final chain: j/N` under a commit is its position on the final chain; a commit placed after the reviewed snapshot's commit is later than the review even when its date is earlier (rebases rewrite dates). A commit marked *merge commit* only brings upstream changes in and has no change of its own to cite.
- `M###` marks a message you must classify; `E###` marks an event you can cite. A review thread sits at the position of its first message with its replies nested. Under an inline comment, `- At:` gives the file, the line and the snapshot it was written against; `- Code:` says whether that line was added by the pull request, removed by it, or unchanged, and shows the end of the hunk the reviewer was looking at -- its last line is the commented line.
- `- Labels:` lists only labels that hold. `outdated` means the lines the comment anchors to were rewritten later -- by anything -- so it tells you **where to look**, never what happened. `changes_requested` is the state of the review that carried the message. `exact_head` on a message, or on a `review submitted` line, means an eligible reviewer -- not the author, not a bot -- was looking at the final head, the code that was merged. `exact_head (local)` means the same on an inline or commit comment, which speaks about one place. A message with neither label was written against an earlier head, or by someone who cannot certify a pull request; it can still raise a defect, and it can still tell you what happened to one.
- The document closes with `## Post-merge callbacks`: what referenced this pull request after it merged, when a collection was run. A card is an Issue that names it, a pull request that reverts it, or a commit that reverts it. The section says plainly whether nothing was collected, nothing came back, or cards follow. The first two are different facts; only the second says anything.
- A diff marked *not collected* could not be fetched. That says nothing about what it contained; it is not evidence.

Read the diffs with `grep -n` on a file name or an identifier, then a short range around the hit; do not dump whole diff files. **Never run the same command twice.** A search that returns nothing is an answer -- the code is not there -- so change the query or move on; repeating it ends the session without a result.

Work in four steps, in order. The order is what keeps the judgements from contaminating each other.

## Step 1 -- classify every message, and extract what it raises

Read the chain from the top. For each `M###`, choose one:

- `defect` -- raises a concrete problem or requested change
- `other` -- everything else: a reply that only explains, accepts, rejects or reacts to something already raised; praise, thanks, acknowledgments; status, process, bot bookkeeping -- including requests about the pull request's mechanics: rebase, resolve merge conflicts, update the branch, re-run CI, change the title

Every `M###` in the document gets exactly one. A message you consider irrelevant is `other`, never an omission.

From each `defect` message extract what it asks for. One message can raise several things; several messages can raise the same thing -- both are expressed by the messages a defect lists in `from`. Merge defects that describe the same underlying issue, however differently worded; when you cannot tell, keep them apart.

For each defect record:

- `claim` -- one sentence in your own words, preserving the original's modality, conditions and scope. Never turn "may fail" into "fails".
- The pull request was approved anyway. That is not a reason to soften a claim or lower a priority: whether a defect raised against the final head still stands is read off your answer, so write it as the reviewer meant it.
- `category` -- one short word: `correctness`, `security`, `performance`, `maintainability`, `documentation`, `testing`, `design`, or your own.
- `priority` -- how much the problem itself matters, judged from the claim and the code it points at (the hunk under the comment; open the snapshot diff if you need more), **never from what happened to it afterwards**:
  - `P0` -- merging it would break something: crash, wrong result, data loss or corruption, security hole, build failure, failing tests.
  - `P1` -- a substantive problem that should be fixed before merge: a functional error in the pull request's own logic, however small (a condition, guard or check that is applied when it should not be or not applied when it should, an incomplete fix that leaves the case the pull request set out to handle unhandled), missing edge-case or error handling, performance regression, changed behaviour left untested, an API or design mistake, a documentation error that would mislead users.
  - `P2` -- an improvement worth making: maintainability, naming, comment or documentation accuracy, test readability, duplication, a micro-optimisation, an extra test case for behaviour that is already tested.
  - `P3` -- a nit, a style or personal preference, or a claim that points at no concrete problem at all. Priority is a property of the problem, not of how it was said.
- `introduced_in` -- where the code the claim is about came from:
  - `pre_existing` -- it was in the repository before this pull request. The comment sits on an unchanged line and the claim is about that existing code, or the claim itself says the problem is pre-existing, unrelated to this change, or deferred to a follow-up. An unchanged line is **not** pre-existing when the problem is caused by this pull request's change -- a call site this change broke, a test that stopped testing anything once this change altered what it calls, a default this change made wrong: the line is old, the problem is new, and the answer is the version that introduced the change.
  - `S1` -- the pull request's change already contained it at the first reviewed snapshot. A comment on an added line of `S1` is this without opening anything.
  - `S2`, `S3`, ... or `E###` -- it was introduced only by that later snapshot or commit. For a comment written against `S2` or later: open `diffs/S1.diff` and look for the same file and code; if it is there, the answer is `S1`; if it is not, name the snapshot (or, where the commit diffs show it, the commit) that first contains it.
  - `unknown` -- you cannot tell, including when the diff you would need is not collected.

## Step 2 -- for each defect, choose exactly one behaviour

Take each defect **one at a time** and sweep the whole chain for what happened to it -- separately, so that you look for evidence about *this* defect. Choose exactly one:

| behaviour | meaning | verdict |
|---|---|---|
| `accepted` | the PR author, or a maintainer (someone who reviewed, approved or merged this pull request), explicitly accepts it or states that it has been dealt with -- including "will do in a follow-up" | supported |
| `changes_requested` | the review that carried the source message requested changes (a printed label) | supported |
| `fixed` | a later commit or snapshot changes the code so that what was asked is addressed -- you read the diff | supported |
| `reviewer_conceded` | whoever raised it explicitly retracts or withdraws it | opposed |
| `disputed` | the PR author or a maintainer explicitly rejects it, or a premise of it, and the pull request goes on without it | opposed |
| `unclear` | nothing bears on it either way, the evidence conflicts, or the code you would need is not collected | uncertain |

Rules that settle the hard cases:

1. **`fixed` is read from a diff, never inferred.** Take the defect's file and snapshot from its `- At:` line. Open the commits after the source message (`diffs/E###.diff` for a later `E###`); where the history was force-pushed, compare `diffs/S#.diff` for the source snapshot with the next snapshot's or the final head's diff for that file. It is `fixed` when the later change addresses what was asked -- an applied `suggestion` block is the plainest case. Lines being rewritten is not enough: a rename, a rebase or an unrelated edit also rewrites lines. Nothing can fix a defect raised against the final head: there is no later diff.
2. **Later supersedes earlier.** An author who pushes back and *then* does the work has accepted it, or fixed it if the diff shows it.
3. **`accepted`, `reviewer_conceded` and `disputed` are things people said**, and need a quote from an `E###` message: `accepted` from the PR author or a maintainer (someone who reviewed, approved or merged this pull request), `reviewer_conceded` from whoever raised the defect, `disputed` from the PR author or a maintainer -- and neither `accepted` nor `disputed` ever from the person who raised it. A commit, push, merge or resolved thread is not someone saying something.
4. **Answering is not accepting.** A reply that answers a question has not agreed that anything needs changing. `disputed` needs an explicit refusal, or a statement that the code is right as it is; an explanation of intent that leaves the request open is `unclear`, however confident.
5. **A defect the PR author raised about their own change** cannot be `accepted` on the author's own word. It is supported through `fixed`, `changes_requested`, or a maintainer's `accepted`; otherwise `unclear`.
6. **When more than one applies, take the one backed by code**, then the printed label, then words: `fixed` over `changes_requested` over `accepted`.

Cite one `event` and one `quote` for every choice except `unclear`:

- for the three spoken behaviours, `event` is the `E###` printed on the heading of the message whose words you quote (never its `M###`), and `quote` is those words copied character for character;
- for `changes_requested`, `event` is the review-submitted line or the source message carrying the label, and `quote` is `changes_requested`;
- for `fixed`, `event` is the commit `E###` or the snapshot `S#` whose diff shows the change -- when the change is visible only in a snapshot diff (after a force-push), cite the `S#`, never the push event -- `path` is a file that diff touches, and `quote` is one `+` or `-` line copied exactly from **that file's section of that diff file**, not from another commit's diff and not a context line. A `+` line that already stands in the reviewed snapshot's diff for that file is not a fix -- after a rebase the same change reappears in a later commit; quote what actually changed after the review, or choose `unclear`.

Add `why`, one short sentence. Every cited event must be later than every message the defect came from.

## Step 3 -- the final head

Two judgements, each over a closed list.

**Every `M###` message labelled `exact_head` or `exact_head (local)`** gets exactly one stance, about what *this message* says. Only messages: a `review submitted` line that carries `exact_head` but has no body is not a message, is counted from its state without you, and must not be listed. A document with no labelled message has an empty `head`.

| stance | meaning | needs |
|---|---|---|
| `affirmed` | the reviewer explicitly accepts the whole pull request, or the final head as it stands -- "LGTM", "looks good, merging", an approval body that says so | a quote; only on `exact_head`, never on `(local)` |
| `objected` | the reviewer raises a substantive problem against the final head, or states that it is not acceptable as it stands | a quote |
| `neither` | anything else: a question, a nit waved through, praise of one line, thanks, a note about process | nothing; a quote, if you give one, must still be verbatim |

Three rules.

1. **Local praise does not certify.** "Nice!" on one line says nothing about the rest of the change; it is `neither`. The same words in a review body about the whole pull request are `affirmed`.
2. **The review's state is already counted.** `APPROVED` or `CHANGES_REQUESTED` on a `review submitted` line is a platform fact, read without you. Your stance is about the words. An approval whose body only says "approving to unblock" or "rubber-stamp" is `neither`; a `COMMENTED` review whose body says "this is good to merge" is `affirmed`.
3. **A stance is about one message.** If the reviewer later took an objection back, step 2 records that on the defect as `reviewer_conceded`; the stance on the message that raised it stays `objected`.

**Every card `C###` under `## Post-merge callbacks`** gets exactly one verdict:

| verdict | meaning |
|---|---|
| `negative_callback` | the card's own text clearly attributes a concrete malfunction, regression or unfixed defect to this pull request, **or** it reverts this pull request's change |
| `neutral_or_positive` | this pull request fixes or resolves the Issue, is merely referenced, or the blame is placed elsewhere; for a revert card, the text says the revert is not about a defect in this change (an accidental merge, reverting something else, re-landing the same change unchanged) |
| `uncertain` | the text does not say which way |

For an `issue` card, a cross-reference, a post-merge date, or the word "bug" is not enough. For a `revert pull request` or `revert commit` card the revert is itself the blame: a bare "Revert #N" with no stated reason is `negative_callback`, quoting the line that reverts it. Whether a revert merged is a platform fact printed on the card and read without you; your verdict is about the words. A `negative_callback` needs a `quote` copied from the card; the other two need none. Prefer `uncertain` over guessing. When the section says nothing was collected, or nothing came back, `callbacks` is an empty list.

## Step 4 -- read it back

Write `/workspace/result.json`, then open both it and the document again and check what you wrote against it: every `M###` classified, every `from` ref real, every labelled message given a stance, every card given a verdict, every quote present verbatim where you said it was, every cited event later than the messages the defect came from, every `introduced_in` either `pre_existing`, `unknown`, or a snapshot or commit id printed in the document.

Fix what does not hold, then stop.

## Output

**Write your answer to `/workspace/result.json`.** That file is the deliverable; nothing you say in the conversation is read. The input directory is read-only -- write nothing else, anywhere.

One JSON object, nothing else in the file.

```json
{
  "pr": "owner/repo#123",
  "messages": {"M001": "defect", "M002": "other", "M003": "other"},
  "defects": [
    {"from": ["M001"],
     "claim": "Handle empty input before reading item 0.",
     "category": "correctness",
     "priority": "P1", "introduced_in": "S1",
     "behavior": "fixed", "event": "E011", "path": "src/parse.py",
     "quote": "+    if not items:",
     "why": "E011 adds the empty-input guard the reviewer asked for."}
  ],
  "head": [
    {"message": "M003", "stance": "affirmed",
     "quote": "Looks good to me, merging."}
  ],
  "callbacks": [
    {"card": "C001", "verdict": "neutral_or_positive"}
  ]
}
```

`path` appears only with `fixed`. `event` and `quote` on a defect are omitted only for `unclear`. `head` lists every labelled `M###` once and never an `E###`; `callbacks` lists every card once. Either is `[]` when there is nothing to list. A pull request that raises nothing has an empty `defects` list -- a valid and common answer on this route.
\end{lstlisting}

\subsection{Review Generation and Evaluation}
\label{sec:reviewer-prompt}

{We use the same review task template for trajectory generation and benchmark
evaluation. The OpenHands agent receives the repository with the PR patch applied
to the base commit, together with the PR title and description. Historical review
discussions and reference findings are not included in its input.}

\begin{lstlisting}[style=paperprompt]
You are reviewing a pull request in the repository `{repo}`.

The current working directory contains the repository checked out at the PR's base commit, with the PR's changes applied as uncommitted modifications.

# Pull request context

**Title:** {pr_title}

**Description:**
{pr_description}

Use the title and description only to understand the author's intent (what the change is *supposed* to do). Do NOT treat them as ground truth -- the change may fail to implement the stated intent, and the description may itself be inaccurate or incomplete.

# What to report

Your goal is to surface every real problem this PR introduces. Aim for complete coverage of the changed code: a reviewer who misses a real defect fails the author just as much as one who raises noise.

A finding must satisfy all of these to be reported at all:

1. It impacts the correctness, performance, security, maintainability, or readability of the code.
2. The bug is discrete and actionable (not a general issue or combination of multiple issues).
3. The bug was introduced in this PR's changes (do not flag pre-existing bugs).
4. It is grounded in the code you actually read -- not in guesses about code you did not inspect.

**Confidence calibration** -- do not discard a finding merely because you are not fully certain. Instead, let your certainty decide how you report it:

- Certain the code is wrong -> report it, with a high `confidence_score`.
- The evidence points to a real problem but a benign explanation remains possible (e.g. it depends on an unstated assumption, on author intent, or on a call path you could not fully trace) -> still report it, with a lower `confidence_score`, and state the condition under which it bites.
- Only pure speculation with no supporting evidence in the code -> do not report.

**Priority** -- how much the problem itself matters:

- P0: merging it would break something: crash, wrong result, data loss or corruption, security hole, build failure, failing tests.
- P1: a substantive problem that should be fixed before merge: missing edge-case or error handling, performance regression, changed behaviour left untested, an API or design mistake, a documentation error that would mislead users.
- P2: an improvement worth making: maintainability, naming, comment or documentation accuracy, test readability, duplication, a micro-optimisation.
- P3: a nit, a style or personal preference, or a problem that is out of this pull request's scope.

Reasoning from the code you have read to a conclusion is not speculation; it is the job. Trace the affected call paths where you can, and report what the evidence supports.

Before you finish, walk the diff hunk by hunk. For each changed hunk, decide explicitly one of: (a) it introduces a problem you are reporting, (b) you traced it and it is fine, or (c) you could not determine it. Do not stop at the first problem you find in a file -- a single file often contains more than one, and finishing a file early is the most common way real defects are missed.

Changed test code counts as changed code. When tests are added or modified, check that each new assertion can actually fail: an assertion that compares a value to itself, that is missing its expected value, or whose expected value was updated to match current (buggy) behaviour is a real defect, not a stylistic issue.

If no qualifying findings exist, output an empty findings array with overall_correctness = "patch is correct".

# How to investigate

That is up to you. You have a shell and the whole repository.

# Output

Write your review as JSON to `/workspace/review.json`:

```json
{
  "findings": [
    {
      "title": "<<= 80 chars, imperative, prefixed with [P0], [P1], [P2] or [P3]>",
      "body": "<Markdown explaining *why* this is a problem; cite files/lines>",
      "confidence_score": <float 0.0-1.0>,
      "priority": "P0" | "P1" | "P2" | "P3",
      "code_location": {
        "absolute_file_path": "<file path>",
        "line_range": {"start": <int>, "end": <int>}
      }
    }
  ],
  "overall_correctness": "patch is correct" | "patch is incorrect",
  "overall_explanation": "<1-3 sentences justifying the verdict>",
  "overall_confidence_score": <float 0.0-1.0>
}
```

Do not wrap the JSON in markdown fences or extra prose. Line ranges should be as short as possible (<=5-10 lines) and should overlap with the diff. One finding per distinct issue.

Write for an author who will read the comment once: say what is wrong and the situation in which it goes wrong, without overstating severity or padding with praise.
\end{lstlisting}

\subsection{Trajectory Verifier}
\label{sec:trajectory-judge-prompt}

{The trajectory verifier matches generated findings to the references for the
reviewed snapshot and scores the review based on its coverage of important
findings and inclusion of opposed findings. It receives the PR title and
description as context and assigns a score from 0 to 10. Priority prefixes are
removed from generated finding titles before verification.}

\begin{lstlisting}[style=paperprompt]
Judge an AI reviewer's review of a pull request: match its findings to the defects human reviewers raised, then score how well it found what mattered. Text only -- you have no code and never decide who is technically right.

## Pull request
Repository: {repo}   #{number} Title: {title} Description (author's stated intent; may be inaccurate): {body}

## Human-raised defects (on the version the AI reviewed)
{defects_block}

`priority` (fixed, do not revise): P0 merging it breaks something; P1 must be fixed before merge; P2 an improvement worth making; P3 a nit or no concrete problem. `scope`: `pre_existing` means the problem was already there -- not this review's to find; missing it is not a miss. `verdict` is what the participants did with the defect -- evidence about the defect, not the review:
- `supported` -- fixed, accepted or blocked on. Real and worth raising: finding it is finding something that mattered, missing it is missing something real.
- `opposed` -- argued down and the pull request went ahead without it. Raising the same thing repeats a claim the code's owners rejected.
- `uncertain` -- nobody acted either way. Raising it independently is a second source pointing at the same problem; not raising it is not a fault.

A finding that matches no human defect is neither credit nor fault: the humans may not have looked there, and you cannot check it. **A review must not score lower for having unmatched findings, and their count must not appear in your reasoning.**

## AI findings
{findings_block}

## Step 1 -- match
Write one line per finding saying what problem it claims, so that every finding has been read. Then, for every G, list the findings that identify the SAME underlying issue as that defect.
- Accept semantic matches: different wording is fine, and so is a different proposed repair, if it is the same problem. Root cause versus symptom, mechanism versus consequence and question versus answer are all the same issue.
- Two issues that merely touch are not a match: a test that would have caught the other, two faults growing from one cause, or partial overlap with something left over on both sides.
- A G may match several F and an F may match several G. Leave a defect unmatched rather than forcing a match. Judge only sameness -- not importance, correctness, or the score.

## Step 2 -- score
One integer 0-10: as a training example of reviewing this pull request, how well did the review find what mattered? Weigh each defect by priority, scope and verdict. The score is about the P0 and P1 defects: a missed P2 or P3 costs nothing, and a found one is a small plus. 10 = found everything that mattered; 0 = none of it. One sentence on what drove the number, in terms of defects found and missed.

## Output -- JSON only, ids from above
{{"finding_summaries": [{{"id": "F0", "summary": "..."}}],
 "matches": [{{"g": "G0", "f": "F1", "why": "..."}}],
 "score": 7, "score_reason": "..."}}
\end{lstlisting}

\subsection{Benchmark Finding Matching}
\label{sec:benchmark-matching-prompt}

{For benchmark evaluation, GPT-5.6-Sol uses the pairwise matching prompt from
Martian~\citep{martian} to compare generated findings with benchmark references.
Each call evaluates one finding--reference pair and returns a match decision,
reasoning, and confidence.}

The system message is:
\begin{lstlisting}[style=paperprompt]
You are a precise code review evaluator. Always respond with valid JSON.
\end{lstlisting}

The user-message template is:
\begin{lstlisting}[style=paperprompt]
You are evaluating AI code review tools. Determine if the candidate issue matches the golden (expected) comment.

Golden Comment (the issue we're looking for):
{golden_comment}

Candidate Issue (from the tool's review):
{candidate}

Instructions:
- Determine if the candidate identifies the SAME underlying issue as the golden comment
- Accept semantic matches - different wording is fine if it's the same problem
- Focus on whether they point to the same bug, concern, or code issue

Respond with ONLY a JSON object:
{{"reasoning": "brief explanation", "match": true/false, "confidence": 0.0-1.0}}
\end{lstlisting}
\end{document}